\documentclass[a4paper,onecolumn,11pt,unpublished]{quantumarticle}
\pdfoutput=1
\usepackage[utf8]{inputenc}
\usepackage[T1]{fontenc}
\usepackage{amsmath,amssymb,amsthm,mathtools}
\usepackage{thmtools,thm-restate}
\usepackage{booktabs}
\usepackage{enumitem}
\usepackage{microtype}
\usepackage{xspace}
\usepackage{tikz}
\usepackage[numbers,sort&compress]{natbib}
\usepackage{hyperref}
\usepackage[capitalise,nameinlink]{cleveref}

\theoremstyle{plain}
\newtheorem{theorem}{Theorem}
\newtheorem{lemma}[theorem]{Lemma}
\newtheorem{proposition}[theorem]{Proposition}
\newtheorem{corollary}[theorem]{Corollary}
\newtheorem{fact}[theorem]{Fact}
\theoremstyle{definition}
\newtheorem{definition}[theorem]{Definition}
\theoremstyle{remark}
\newtheorem{remark}[theorem]{Remark}
\crefname{fact}{Fact}{Facts}
\Crefname{fact}{Fact}{Facts}

\newcommand{\MWC}{\textup{\textsc{MWC}}\xspace}   
\newcommand{\MWT}{\textup{\textsc{MWT}}\xspace}   
\newcommand{\Q}{\mathrm{Q}}
\newcommand{\Ot}{\widetilde{O}}

\newcommand{\polylog}{\operatorname{polylog}}
\newcommand{\RVW}{Roditty and Vassilevska Williams}

\begin{document}

\title{Quantum Query Complexity of Weighted Triangle Problems}
\author{Naman Goyal}
\orcid{0009-0007-3300-6213}
\affiliation{Indian Institute of Technology Delhi, New Delhi, India}
\email{ee3240913@iitd.ac.in}

\begin{abstract}
We study triangle problems on $n$-vertex graphs whose edge weights are read by quantum queries to the adjacency matrix.
For unweighted triangle detection the best algorithm uses $O(n^{5/4})$ quantum queries, while for weighted problems the learning graph of Lee, Magniez and Santha gives $O(n^{9/7})$.
We show that deciding whether some triangle has weight at most $t$ costs $O(n^{5/4})$ quantum queries for every finite set of real weights and every $t$.
Hence a minimum weight triangle with weights in $\{1,\dots,M\}$ can be found with $O(n^{5/4}\log M)$ queries and a negative triangle with $O(n^{5/4})$.
The proof runs the analyses of Le Gall and of Carette, Lauri\`ere and Magniez with an apex keeping a pair only if it closes the pair more cheaply than every sampled vertex, and it proves the parts of the second analysis that it uses over every finite alphabet.
The same construction handles every triangle predicate at a cost $w^{1/4}$ in the width $w$ of its slices: a triangle of weight exactly $s$ with weights in $\{1,\dots,M\}$, $M\le n^{1/3}$, can be found with $O(n^{5/4}M^{1/4})$ queries, while over large alphabets some exact sums need $n^{9/7-o(1)}$ queries, by a result of Belovs and Rosmanis.
We also show that $1$-local reductions to unweighted detection need oracle graphs with about $nM^{2/3}$ vertices in total, and that under the Quantum APSP Conjecture negative triangle has a polynomial gap between quantum queries and quantum time.

\end{abstract}

\maketitle

\section{Introduction}
\label{sec:intro}

The triangle problem, to decide whether a graph contains three pairwise adjacent vertices, is one of the most studied problems in quantum query complexity, and its best algorithm uses $O(n^{5/4})$ quantum queries to the adjacency matrix~\cite{legall2014triangle,carette2020extended}.
One might expect edge weights to cost more.
Le Gall wrote that unweighted triangle finding is easier than its edge-weighted version, and that his combinatorial ideas, which give $n^{5/4}$, cannot be used for edge-weighted graphs~\cite[abstract]{legall2014triangle}.
His remark concerns triangles of exactly a given weight, and there Belovs and Rosmanis proved that $n^{9/7}$ queries are nearly necessary over large alphabets~\cite{belovs2014power}.
We show that for thresholds the weights cost nothing: deciding whether some triangle has weight at most $t$ takes $O(n^{5/4})$ quantum queries for every finite set of weights and every $t$.

The threshold problems are the weighted triangle problems of classical fine-grained complexity.
In the \emph{minimum weight triangle} problem (\MWT) the edges carry integer weights and the task is to find a triangle of minimum total weight; in the \emph{negative triangle} problem the weights may be negative and the task is to decide whether some triangle has negative total weight.
Vassilevska Williams and Williams proved that negative triangle is equivalent to all-pairs shortest paths (APSP) under subcubic reductions~\cite{vassilevska2018subcubic}, and \RVW{} proved that \MWT{} and the minimum weight cycle problem (\MWC{}) have equivalent running times~\cite[Corollary~2]{roditty2011minimum}.
Our bound therefore gives, under the Quantum APSP Conjecture, a natural problem whose quantum time exceeds its quantum query complexity by a factor $n^{1/4-o(1)}$ (\Cref{cor:nt-gap}).

\subsection{The model}
\label{sec:model}

The input is a weight function $\omega$ on the $\binom n2$ unordered pairs of distinct vertices of an $n$-vertex set $V$: $\omega(u,v)$ is the weight of the edge $\{u,v\}$, and $\omega(u,v)=\infty$ if $\{u,v\}$ is not an edge.
The weights come from a finite set $\Sigma\subset\mathbb{R}\cup\{\infty\}$, each written with a fixed binary code.
A quantum query is the unitary
\[
O_\omega\colon|u,v\rangle|b\rangle\mapsto|u,v\rangle|b\oplus\omega(u,v)\rangle,
\]
where $\oplus$ is the bitwise exclusive or of codes, so a single query can act on a superposition of pairs.
A quantum query algorithm alternates unitaries that do not depend on $\omega$ with applications of $O_\omega$, starting from a fixed state, and then measures.
Its cost is the number of applications of $O_\omega$, and it must be correct with probability at least $2/3$ on every input.
We write $\Q(f)$ for the least cost of such an algorithm for $f$.
A query returns a whole weight, whatever the length of its code, so bounds in this model need not depend on $\Sigma$; \Cref{sec:time} counts queries to single bits, which costs a factor of the code length.

With classical queries all problems in this paper cost $\Theta(n^2)$, already for unit weights: a complete bipartite graph with two equal sides plus at most one edge inside a side has a triangle exactly when the extra edge is present, so each problem contains the OR of $\Theta(n^2)$ bits.
The question is how far below $n^2$ each problem goes with quantum queries.

\subsection{What was known}

Grover search finds a triangle with $O(n^{3/2})$ quantum queries.
Magniez, Santha and Szegedy improved this to $\Ot(n^{13/10})$~\cite{magniez2007triangle}, Belovs to $O(n^{35/27})$ with learning graphs~\cite{belovs2012learning}, Lee, Magniez and Santha to $O(n^{9/7})$~\cite{lee2013triangle,lee2017triangle}, also obtained as $\Ot(n^{9/7})$ by Jeffery, Kothari and Magniez with nested quantum walks~\cite{jeffery2013nested}, and Le Gall to $\Ot(n^{5/4})$~\cite{legall2014triangle}; Carette, Lauri\`ere and Magniez removed the logarithmic factors and obtained $O(n^{5/4})$ with an adaptive learning graph~\cite[Theorem~5.1]{carette2020extended}.
For a long time the best lower bound was $\Omega(n)$, until Cornelissen, Gilani and Zhou proved that finding a triangle requires $\Omega(n^{13/12})$ quantum queries~\cite[Theorem~1.1]{cornelissen2026triangle}.

A learning graph describes a query algorithm by the orders in which it may load the pairs of a certificate, and when its arc weights are fixed before the input is seen (a non-adaptive learning graph), its cost depends only on which sets of pairs are certificates.
Hence the learning graph of Lee, Magniez and Santha decides every property certified by the three pairs of a triangle, such as ``some triangle has weight at most $t$'', with $O(n^{9/7})$ queries~\cite[Section~1 and Lemma~12]{lee2017triangle}, as Le Gall notes~\cite[p.~3]{legall2014triangle}.
With the noisy binary search of Feige, Raghavan, Peleg and Upfal~\cite{feige1994noisy} over $t$ this gives \MWT{} with $O(n^{9/7}\log M)$ queries for weights in $[M]=\{1,\dots,M\}$, and negative triangle with $O(n^{9/7})$; these bounds are not written down anywhere we know of, and \Cref{tab:results} marks them as derived.
For exact sums, Belovs and Rosmanis state the bound $O(n^{9/7})$ and prove that deciding whether some triangle has total weight divisible by $q$ requires $\Omega(n^{9/7}/\sqrt{\log n})$ quantum queries when $q\ge2\binom n3$~\cite{belovs2014power}, and Li and Li give a deterministic algorithm with $O(n^{9/7})$ queries that finds a triangle of a given weight when there is at most one~\cite{li2025derandomization}.

\subsection{Our results}

For a finite set $\Sigma\subset\mathbb{R}\cup\{\infty\}$ and a real number $t$, a triangle $\{u,v,z\}$ is \emph{light} if $\omega(u,v)+\omega(v,z)+\omega(u,z)\le t$, and $f_t(\omega)=1$ if some triangle is light.
Weights may be negative, and a triangle containing a non-edge has weight $\infty$ and is never light.

\begin{restatable}{theorem}{thmthreshold}
\label{thm:threshold}
For every finite set $\Sigma\subset\mathbb{R}\cup\{\infty\}$ and every real $t$, we have $\Q(f_t)=O(n^{5/4})$, with a constant that depends neither on $\Sigma$ nor on $t$.
A light triangle can be found, if one exists, with $O(n^{5/4})$ quantum queries and bounded error.
\end{restatable}

For weights in $\{1,\infty\}$ and $t=3$, $f_t$ is triangle detection, so the theorem matches the best known algorithm for it.
With a binary search over $t$ in which every positive answer comes with a triangle that can be checked (\Cref{lem:onesided}), we obtain the two standard problems.

\begin{restatable}{corollary}{cormwt}
\label{cor:mwt}
In the adjacency-matrix model the following hold.
\begin{enumerate}[label=(\alph*),leftmargin=*,itemsep=0pt]
\item With weights in $[M]\cup\{\infty\}$, the minimum weight of a triangle and a triangle of that weight can be found with $O(n^{5/4}\log M)$ quantum queries.
\item With integer weights in $\{-M,\dots,M\}\cup\{\infty\}$, a negative triangle can be detected and found with $O(n^{5/4})$ quantum queries, for every $M$.
\item Both statements, and \Cref{thm:threshold}, hold for directed graphs, where a triangle is a directed cycle $x\to y\to z\to x$.
\end{enumerate}
\end{restatable}

\begin{table}[t]
\centering
\renewcommand{\arraystretch}{1.15}
\footnotesize
\setlength{\tabcolsep}{4pt}
\begin{tabular}{@{}llll@{}}
\toprule
Problem & Published before & This paper & Lower bound\\
\midrule
Unweighted detection & $O(n^{5/4})$~\cite{legall2014triangle,carette2020extended} & & $\Omega(n^{13/12})$~\cite{cornelissen2026triangle}\\
Threshold $f_t$, every $\Sigma$ and $t$ & $(O(n^{9/7}))^{a}$ & $O(n^{5/4})$, Thm.~\ref{thm:threshold} & $\Omega(n^{13/12})$, Cor.~\ref{cor:mwt-lower}\\
\MWT, weights in $[M]$, $M\ge2$ & $(O(n^{9/7}\log M))^{a}$ & $O(n^{5/4}\log M)$, Cor.~\ref{cor:mwt} & $\Omega(n^{13/12})$, Cor.~\ref{cor:mwt-lower}\\
Negative triangle & $(O(n^{9/7}))^{a}$ & $O(n^{5/4})$, Cor.~\ref{cor:mwt} & $\Omega(n^{13/12})$, Cor.~\ref{cor:mwt-lower}\\
Exact sum, weights in $[M]$, $M\le n^{1/3}$ & $O(n^{9/7})$~\cite{belovs2014power,li2025derandomization} & $O(n^{5/4}M^{1/4})$, Cor.~\ref{cor:exact-width} & $\Omega(n^{13/12})$, Cor.~\ref{cor:mwt-lower}\\
Exact sum, alphabet $q\ge2\binom n3$ & $O(n^{9/7})$~\cite{belovs2014power,li2025derandomization} & & $\Omega(n^{9/7}/\sqrt{\log n})$~\cite{belovs2014power}${}^{b}$\\
\bottomrule
\end{tabular}
\caption{Quantum query complexity of triangle problems in the adjacency-matrix model. Bounds in parentheses, marked~${}^{a}$, are not stated in earlier papers; we derive them from the learning graph of Lee, Magniez and Santha~\cite[Lemma~12]{lee2017triangle}, with noisy binary search~\cite{feige1994noisy} for \MWT. The mark~${}^{b}$ means that the bound holds for one of the exact sums $q$ and $2q$ (\Cref{cor:exact-sum}). The bound of Li and Li is for inputs with at most one triangle of the given weight. The lower bounds of the rows with weights in $[M]$ hold for $M\ge2$.}
\label{tab:results}
\end{table}

\Cref{tab:results} lists the bounds.
Lower bounds for unweighted triangles transfer: unweighted detection embeds into $f_t$ with two weights (\Cref{prop:embed}), so the bound of Cornelissen, Gilani and Zhou gives $\Omega(n^{13/12})$ for $f_t$, \MWT{} and negative triangle (\Cref{cor:mwt-lower}).
That bound comes from an unrefereed preprint, and \Cref{cor:mwt-lower} stands or falls with it.
For every $M\ge2$ the query complexity of \MWT{} thus lies in the window known for unweighted triangle detection, up to the factor $\log M$.

\paragraph{Beyond thresholds.}
The proof of \Cref{thm:threshold} works for every rule that keeps, for each apex, a set of pairs that is decided locally, keeps every triangle that avoids the sample, and is small on average (\Cref{def:rule,prop:kept-rule}).
For a predicate of a pair weight and two apex weights, let $I(\beta)$ be the set of pair weights that the apex weights $\beta$ complete to a witness, and call the least number of chains under inclusion that cover the nonempty sets $I(\beta)$ the \emph{width} $w$ of the predicate.
Thresholds have width $1$, and the price order becomes the inclusion order on the sets $I(\beta)$.
We show that a predicate of width $w\le n^{1/3}$ costs $O(w^{1/4}n^{5/4})$ quantum queries (\Cref{thm:width}).
Exact sums over $[M]$ have width at most $M$, so a triangle of weight exactly $s$ can be found with $O(n^{5/4}M^{1/4})$ queries for $M\le n^{1/3}$ (\Cref{cor:exact-width}), which beats the $O(n^{9/7})$ of Lee, Magniez and Santha for $M<n^{1/7}$.
Over alphabets of size $q\ge2\binom n3$, by contrast, Belovs and Rosmanis show that some exact sums need $n^{9/7-o(1)}$ queries (\Cref{cor:exact-sum}).

\paragraph{Black-box reductions.}
A reduction from $f_t$ to unweighted detection that loses only a factor $\polylog(nM)$ would turn every future triangle algorithm into one for \MWT{}.
A \emph{$1$-local OR reduction} answers $f_t$ as the OR of unweighted detection on graphs $H_1,\dots,H_K$ in which each pair is always an edge, never an edge, or an edge exactly when one input weight lies in a fixed set.
For $t=M+2$ the oracle graphs of every such reduction satisfy $\sum_i\binom{n_i}3\ge\binom n3\binom{M+1}2$ (\Cref{thm:blackbox}), that is, they need about $nM^{2/3}$ vertices in total, since each triangle of an oracle graph accepts at most one of the $\binom n3\binom{M+1}2$ inputs of a fooling set.
One graph of this size exists (\Cref{prop:crt}), and the bound survives adaptivity, classical queries made by the reduction and one-sided randomness (\Cref{prop:blackbox-ext}).
If a call on $N$ vertices is charged the cost $\Theta(N^\gamma)$ of unweighted detection, such reductions lose a factor $\Omega(M^{2\gamma/3})$ (\Cref{cor:blackbox-cost}).
Some restriction on the reductions is unavoidable, since a barrier against reductions that make no oracle call would be a new lower bound for $f_t$.

\paragraph{Queries against time.}
Nayebi and Vassilevska Williams showed that a quantum algorithm for \MWT{} with time $O(n^{3/2-\varepsilon})$ would give APSP in time $\Ot(n^{5/2-\varepsilon/3})$, and noted that no query lower bound for \MWT{} was known~\cite[Corollary~1 and p.~11]{nayebi2015quantum}.
With \Cref{cor:mwt} the comparison becomes a gap: negative triangle on $m$ vertices with weights polynomial in $m$ takes $O(m^{5/4}\log m)$ queries to the bits of the weights, and under the Quantum APSP Conjecture~\cite[Conjecture~1.3]{ambainis2022matching} it needs time $m^{3/2-o(1)}$ for infinitely many $m$ (\Cref{cor:nt-gap,prop:nt-apsp}).
The same holds for \MWT{}, metricity and related problems (\Cref{prop:nt-family}).

\paragraph{Triangles against cycles.}
The equivalence of \MWT{} and \MWC{} is a statement about time, and in quantum queries the two separate: with weights in $[M]\cup\{\infty\}$, \MWT{} costs $O(n^{5/4}\log M)$, while \MWC{} needs $\Omega(n^{3/2})$ already to decide whether the graph is a forest~\cite[Theorem~3.4]{childs2012minor} (\Cref{thm:separation}).
At $M=1$ this is the known gap between triangle and cycle detection.
A reduction may make many queries of its own, so the separation does not exclude a cheap query version of the reduction of \RVW{}; \Cref{thm:nogo} shows that a reduction with $O(\log n)$ calls to an \MWT{} oracle on $O(n)$ vertices and $\log M'=n^{o(1)}$ must spend $n^{1/4-o(1)}$ queries per oracle weight or $\Omega(n^{3/2})$ queries outside its calls.
For the cycle side, the companion paper~\cite{goyal2026cycles} gives an algorithm for exact undirected \MWC{} with $n^{833/528}\polylog(nM)$ quantum queries.

\subsection{What is new}

\begin{itemize}[leftmargin=*,itemsep=0pt]
\item \Cref{thm:threshold} and \Cref{cor:mwt} extend the analyses of Le Gall~\cite{legall2014triangle} and of Carette, Lauri\`ere and Magniez~\cite{carette2020extended} to weights. New are the weighted kept set (\Cref{lem:decomp,lem:codegree}), the statement for kept-set rules (\Cref{prop:kept-rule}), and the proof over every finite alphabet of the composition rules of Carette, Lauri\`ere and Magniez (\Cref{app:lg}), with two remarks on their hypotheses (\Cref{lem:clm-remarks}). We found no earlier query bound below $n^{9/7}$ for \MWT{}, negative triangle or any threshold predicate.
\item \Cref{thm:width} (predicates of width $w$) with \Cref{cor:exact-width} (exact sums), and the reduction barrier (\Cref{thm:blackbox}, \Cref{prop:crt,prop:blackbox-ext}), are new. \Cref{thm:width} uses the kept-set idea of Le Gall~\cite[Section~4]{legall2014triangle}, the learning graph of Carette, Lauri\`ere and Magniez and the theorem of Belovs and Lee; its new parts are the inclusion order on the sets $I(\beta)$ and the codegree bound with the factor $w$ (\Cref{lem:width-decomp,lem:width-codegree}). \Cref{lem:chain} is an elementary fact about preorders.
\item The rest follows from known work: \Cref{cor:mwt-lower} from Cornelissen, Gilani and Zhou, \Cref{cor:exact-sum} from Belovs and Rosmanis, \Cref{cor:nt-gap} from Nayebi and Vassilevska Williams, \Cref{prop:nt-family} from Vassilevska Williams and Williams, and \Cref{thm:separation} from Childs and Kothari, each with \Cref{thm:threshold}. \Cref{thm:nogo} is a standard composition argument in a model we define, \Cref{lem:pattern} an elementary decomposition, and \Cref{lem:onesided} a simple alternative to noisy binary search that also returns a certificate.
\end{itemize}

\subsection{Techniques}

The algorithms of Le Gall and of Carette, Lauri\`ere and Magniez share one idea.
Sample a set $X$ of about $\sqrt n$ vertices and first look for a triangle through $X$.
If there is none, then for each vertex $z$ it suffices to look at the pairs $\{u,v\}$ that $z$ \emph{closes}, meaning that $zu$ and $zv$ are edges, and that no vertex of $X$ closes; $z$ is an \emph{apex} of such a pair, and a random $X$ makes these \emph{kept sets} small on average.
The obvious weighted version keeps the same pairs, and it is wrong: a heavy vertex $x\in X$ may close $\{u,v\}$ although $\{u,v,z\}$ is light and $\{u,v,x\}$ is not.
The fix is to compare prices: $z$ keeps $\{u,v\}$ when $\omega(z,u)+\omega(z,v)$ is smaller than the same sum for every vertex of $X$.
If $\{u,v,z\}$ is light and some $x\in X$ closed $\{u,v\}$ at most as cheaply, then $\{u,v,x\}$ would be light too, so every light triangle survives when none meets $X$ (\Cref{lem:decomp}).
For a fixed pair, line up the apexes by price (\Cref{fig:price}): the kept apexes lie to the left of the cheapest sampled vertex, and about $\sqrt n$ of them do, whatever the order (\Cref{lem:codegree}).
The learning graph of Carette, Lauri\`ere and Magniez never weights an arc by the value it loads, so it is an adaptive learning graph in the sense of Belovs and Lee, whose theorem holds over every finite alphabet~\cite[Theorem~9]{belovslee2011}.

The black-box barrier is a fooling-set argument: each triangle of an oracle graph accepts a product set of inputs, while the $\binom{M+1}2$ ways to split the weight $M+2$ over the three edges of one triangle are pairwise incompatible.

\subsection{Related work}

D\"urr, Heiligman, H{\o}yer and Mhalla started the study of graph problems with quantum queries to the adjacency matrix~\cite{durr2006quantum}.
Gilani and Zhou proved superlinear lower bounds for detecting large cliques~\cite{gilani2026superlinear}, and Cornelissen, Gilani and Patro studied path and cycle containment~\cite{cornelissen2026cycle}.
For node weights, Akmal and Fischer reduce triangle problems to unweighted detection on few subgraphs~\cite{akmal2026nodeweighted}, a reduction that \Cref{thm:blackbox} rules out for edge weights in the same form.
Sheffield, Vassilevska Williams and Xi study the limits of black-box reductions between triangle problems for classical time~\cite{sheffield2026blackbox}, in a model different from ours.
For zero-weight triangle, Buhrman, Loff, Patro and Speelman compare the query bound with the time under a quantum 3SUM conjecture~\cite[Section~5]{buhrman2021limits}, and Allcock, Bao, Belovs, Lee and Santha note that maximum triangle and metricity are equivalent for quantum algorithms below time $n^{3/2}$~\cite[Proposition~50]{allcock2023divide}.

\Cref{sec:prelim} fixes notation and the quantum tools, \Cref{sec:upper} proves \Cref{thm:threshold} and \Cref{cor:mwt}, \Cref{sec:lower} gives the lower bound and treats nested slices and exact sums, \Cref{sec:blackbox} proves the reduction barrier, \Cref{sec:time} the gap between queries and time, \Cref{sec:separation} the separation from \MWC{}, and \Cref{sec:open} lists open problems; \Cref{app:lg} contains the learning graph in full.

\section{Preliminaries}
\label{sec:prelim}

\paragraph{Inputs and problems.}
Throughout, $V$ is a set of $n$ vertices and the input is a function $\omega\colon\binom V2\to\Sigma$ for a finite set $\Sigma\subset\mathbb{R}\cup\{\infty\}$, accessed by the query $O_\omega$ of \Cref{sec:model}; we put $\omega(v,v)=\infty$ for every $v$.
A pair $\{u,v\}$ with $\omega(u,v)<\infty$ is an \emph{edge}.
A \emph{triangle} is a set of three distinct vertices, its weight is the sum of the weights of its three pairs, and for a real $t$ it is \emph{light} if its weight is at most $t$; $f_t(\omega)=1$ if some triangle is light.
Since $\infty$ exceeds every real number, a light triangle consists of three edges.
With $\Sigma=[M]\cup\{\infty\}$, where $[M]=\{1,\dots,M\}$, the minimum weight triangle problem \MWT{} asks for the least weight of a triangle and a triangle of that weight, and $f_t$ is the predicate ``$\MWT\le t$''.
With $\Sigma=\{-M,\dots,M\}\cup\{\infty\}$, the negative triangle problem asks whether some triangle has weight below $0$.
In a directed graph the input is a function on ordered pairs of distinct vertices, and a triangle is a directed cycle $x\to y\to z\to x$.

\paragraph{Query complexity.}
The quantity $\Q(f)$ is the bounded-error quantum query complexity of $f$, with error at most $1/3$.
We write $\log M$ for $\max\{1,\log_2M\}$, so that it is at least $1$.
The notation $\Ot(g)$ hides factors polylogarithmic in the number $n$ of vertices, or in $m$ in \Cref{sec:time}; factors of $\log M$ are always written out, and \Cref{fact:variable-time} states its own convention.
We assume familiarity with quantum query algorithms; theorem numbers in citations refer to the arXiv versions in the references, except for~\cite{lee2017triangle}, where they refer to the journal version.
We use the following known results.

\begin{fact}[Minimum finding~\cite{durr1996minimum}; search with bounded-error inputs~\cite{hoyer2003search}]
\label{lem:min-finding}
Given query access to $g\colon[N]\to\mathbb{Z}\cup\{\infty\}$, an index of a minimum of $g$ can be found with $O(\sqrt N)$ quantum queries.
Given $N$ bounded-error procedures that each compute a bit, an index whose bit is $1$ can be found, or its absence reported, with $O(\sqrt N)$ invocations.
\end{fact}

\begin{fact}[Variable-time search~\cite{ambainis2010variable}; see also~{\cite[Theorem~2.1]{legall2014triangle}}]
\label{fact:variable-time}
Let $A_1,\dots,A_N$ be bounded-error procedures that compute bits, where $A_i$ makes $Q_i$ queries.
An index $i$ with $A_i=1$ can be found, or its absence reported, with bounded error and $\Ot\bigl(\sqrt{\textstyle\sum_iQ_i^2}\bigr)$ queries, where $\Ot$ hides factors polylogarithmic in $N$ and $\max_iQ_i$.
\end{fact}

\begin{fact}[Acyclicity~{\cite[Theorem~3.4]{childs2012minor}}]
\label{lem:ck-forest}
Deciding whether an undirected $n$-vertex graph is a forest requires $\Omega(n^{3/2})$ quantum queries in the adjacency-matrix model; the hard inputs are Hamiltonian paths and disjoint unions of a path and a cycle that each have more than $n/3$ vertices.
\end{fact}

\paragraph{Learning graphs.}
Learning graphs were introduced by Belovs~\cite{belovs2012learning}.
We use the general form of Belovs and Lee~\cite{belovslee2011}, in which the weight of an arc may depend on the part of the input loaded before the arc.
Let $f\colon\Sigma^D\to\{0,1\}$ be a function on $D$ input positions.
For a set $S\subseteq[D]$ and an input $\omega$, write $\omega_S$ for the restriction of $\omega$ to $S$.

\begin{definition}[Adaptive learning graph]
\label{def:learning-graph}
An adaptive learning graph for $f$ is a rooted directed acyclic graph whose vertices $v$ carry labels $S(v)\subseteq[D]$, with the root labelled $\emptyset$, and in which each arc $e$ goes from a vertex labelled $S$ to a vertex labelled $S\cup\{j\}$ for some $j\notin S$ and carries a weight $w_e(\omega_S)\ge0$ that depends on the input $\omega$ only through $\omega_S$.
For each positive input $\omega$ there is a unit flow $p_\omega$ from the root that vanishes on arcs with $w_e(\omega_S)=0$ and whose sinks have labels containing a $1$-certificate of $f$ at $\omega$.
The \emph{negative complexity} $C^0$ is the maximum of $\sum_ew_e(\omega_S)$ over negative inputs $\omega$, the \emph{positive complexity} $C^1$ is the maximum of $\sum_ep_\omega(e)^2/w_e(\omega_S)$ over positive inputs $\omega$, and the \emph{complexity} is $\sqrt{C^0C^1}$.
\end{definition}

A learning graph whose weights do not depend on the input at all is the non-adaptive learning graph of Belovs~\cite{belovs2012learning}; an arc that loads several positions is a path of single-position arcs.

\begin{fact}[{\cite[Definition~6 and Theorem~9]{belovslee2011}}, {\cite[Theorem~1.1]{lee2011stateconversion}}]
\label{fact:adaptive-lg}
If $f\colon\Sigma^D\to\{0,1\}$ has an adaptive learning graph of complexity $C$, then the general adversary bound~\cite{hoyer2007negative} of $f$ is at most $C$, and $\Q(f)=O(C)$ with an absolute constant, for every finite alphabet $\Sigma$.
\end{fact}

Belovs and Lee prove the first statement for every finite alphabet: their adversary matrix has one vector per arc and assignment of its origin, and every root-to-sink path of a flow crosses the set of arcs where two inputs first differ exactly once.
The second statement is the characterisation of quantum query complexity by the general adversary bound for finite alphabets~\cite[Theorem~1.1]{lee2011stateconversion}, whose constant depends neither on the alphabet nor on $D$.
The composition results of Carette, Lauri\`ere and Magniez that we use (their Lemmas~3.6, 3.7 and~4.1 and Theorem~4.2) only rescale weights by factors that depend on values already loaded, glue graphs together and count arcs, so they produce adaptive learning graphs in the sense of Belovs and Lee~\cite[Definition~6]{belovslee2011}, to which \Cref{fact:adaptive-lg} applies over every finite alphabet~\cite[Theorem~9]{belovslee2011}.
Carette, Lauri\`ere and Magniez also allow weights that depend on the value being loaded, which they call extended learning graphs~\cite[Definition~3.1]{carette2020extended}; their analysis is written for Boolean inputs, and we do not use the extended form.
\Cref{app:lg} states and proves, for every finite alphabet, the parts of their analysis that we use.

\section{Threshold triangles}
\label{sec:upper}

This section proves \Cref{thm:threshold} and \Cref{cor:mwt}.
\Cref{sec:kept} defines the weighted kept set and proves its two properties.
\Cref{sec:clm} states a general result for kept sets, proved in \Cref{app:lg} with the learning graph of Carette, Lauri\`ere and Magniez~\cite{carette2020extended}, and derives \Cref{thm:threshold} from it.
\Cref{sec:legall} gives a second proof, with logarithmic factors, through the quantum walk of Le Gall~\cite{legall2014triangle}; no other result depends on it.
\Cref{sec:mwt} turns decision into finding and proves \Cref{cor:mwt}.

\subsection{The kept set}
\label{sec:kept}

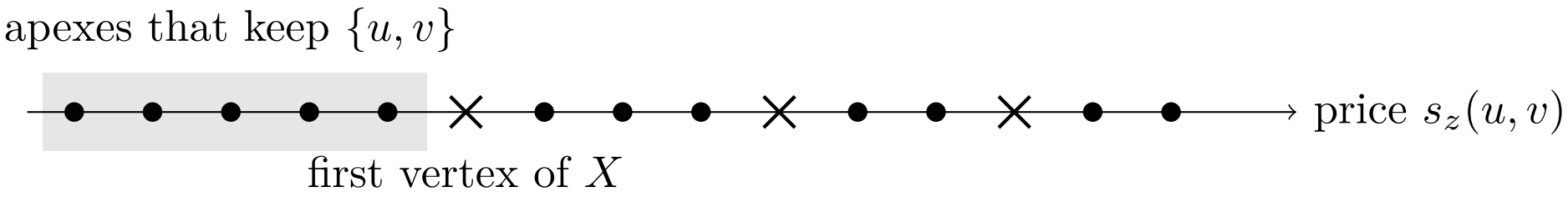
\begin{figure}[t]
\centering
\begin{tikzpicture}[x=0.62cm,y=0.62cm]
\fill[gray!20] (-0.4,-0.5) rectangle (4.5,0.5);
\draw[->] (-0.6,0) -- (15.6,0) node[right] {\small price $s_z(u,v)$};
\foreach \i in {0,1,2,3,4} \fill (\i,0) circle (2.2pt);
\draw[thick] (5-0.2,-0.2) -- (5+0.2,0.2) (5-0.2,0.2) -- (5+0.2,-0.2);
\foreach \i in {6,7,8,10,11,13,14} \fill (\i,0) circle (2.2pt);
\foreach \i in {9,12} \draw[thick] (\i-0.2,-0.2) -- (\i+0.2,0.2) (\i-0.2,0.2) -- (\i+0.2,-0.2);
\node[above] at (2,0.55) {\small apexes that keep $\{u,v\}$};
\node[below] at (5,-0.35) {\small first vertex of $X$};
\end{tikzpicture}
\caption{The apexes of one pair $\{u,v\}$, sorted by the price at which they close it. Crosses are sampled vertices. The apexes that keep $\{u,v\}$ are those left of the cheapest sampled vertex, shaded. For a random sample of size $|X|$ the cheapest sampled vertex has about $n/|X|$ apexes to its left, whatever the prices (\Cref{lem:codegree}). Unweighted detection is the case of two prices, common neighbours first.}
\label{fig:price}
\end{figure}

For vertices $u,v,z$ we say that $z$ \emph{closes} the pair $\{u,v\}$, and call $z$ an \emph{apex} of the pair, when $zu$ and $zv$ are both edges, and we call
\[
s_z(u,v)=\omega(z,u)+\omega(z,v)
\]
the \emph{price} at which $z$ closes it; with $\omega(v,v)=\infty$, the price is finite exactly when $z$ closes the pair.
Both algorithms we build on sample a set $X$ of vertices, look for a triangle through $X$, and otherwise keep, for each apex $z$, only the pairs that $z$ closes and no vertex of $X$ closes.
The natural weighted version keeps the same pairs, and it is wrong: a heavy vertex $x\in X$ may close $\{u,v\}$ although $\{u,v,z\}$ is light and $\{u,v,x\}$ is not, and then the light triangle is lost.
The fix is to compare prices.
For a set $X$ of vertices put $m_X(u,v)=\min_{x\in X}s_x(u,v)$, with $\min\emptyset=\infty$, and for a set $Y$ of vertices let the \emph{kept set} be
\[
\Delta(X,Y,z)=\Bigl\{\{u,v\}\subseteq Y\setminus X:\ s_z(u,v)<m_X(u,v)\Bigr\}.
\]
In words, $z$ keeps the pair $\{u,v\}$ when it closes the pair more cheaply than every sampled vertex (\Cref{fig:price}).
For weights in $\{1,\infty\}$ and $t=3$, $\Delta(X,Y,z)$ is the set $\Delta_G(X,Y,z)$ of Le Gall~\cite[Section~4]{legall2014triangle} without the pairs that meet $X$.
A kept pair has $s_z(u,v)<\infty$, so $z\notin\{u,v\}$ and $z$ closes it.
Membership of $\{u,v\}$ in $\Delta(X,Y,z)$ depends only on $u$, $v$, $z$, $X$ and the weights between $\{u,v\}$ and $X\cup\{z\}$, and not on $Y$, which gives the \emph{heredity} property
\begin{equation}
\label{eq:heredity}
\Delta(X,B,z)=\Delta(X,A,z)\cap\tbinom B2\qquad\text{for } B\subseteq A .
\end{equation}

The first property uses the threshold.

\begin{lemma}[Decomposition]
\label{lem:decomp}
Suppose that no light triangle has a vertex in $X$.
Then for every light triangle $\{u,v,z\}$ we have $\{u,v\}\in\Delta(X,V,z)$.
Conversely, if $\{u,v\}\in\Delta(X,V,z)$ and $\omega(u,v)+s_z(u,v)\le t$, then $\{u,v,z\}$ is a light triangle.
\end{lemma}

\begin{proof}
Let $\{u,v,z\}$ be light.
Then $\omega(u,v)$ is finite, and $u,v,z\notin X$ because the triangle has no vertex in $X$.
Take $x\in X$.
Then $x\notin\{u,v,z\}$, so the triangle $\{u,v,x\}$ has a vertex in $X$ and is not light:
\[
\omega(u,v)+s_x(u,v)>t\ge\omega(u,v)+s_z(u,v).
\]
Subtracting the finite number $\omega(u,v)$ gives $s_x(u,v)>s_z(u,v)$.
The minimum over the finite set $X$ of numbers larger than $s_z(u,v)$ is larger than $s_z(u,v)$, and so is the empty minimum $\infty$; hence $s_z(u,v)<m_X(u,v)$.
For the converse, $s_z(u,v)<\infty$ forces $z\notin\{u,v\}$, so $\{u,v,z\}$ is a triangle, and its weight is $\omega(u,v)+s_z(u,v)\le t$.
\end{proof}

The proof uses neither positive weights nor any property of the sum other than that a lower price is better, and only the finite number $\omega(u,v)$ is subtracted.
The second property holds for every weighting.

\begin{lemma}[Codegree]
\label{lem:codegree}
Let $B\subseteq V$, let $X$ consist of $|X|$ vertices drawn uniformly and independently from $V$, or be a uniform $|X|$-subset of $V$, and let $z$ be a uniform vertex independent of $X$.
Then $\mathbb{E}\,|\Delta(X,B,z)|\le\binom{|B|}{2}/(|X|+1)$, for every weight function $\omega$.
\end{lemma}

\begin{proof}
Fix a pair $\{u,v\}\subseteq B$, and for a vertex $z\notin\{u,v\}$ with $s_z(u,v)$ finite let $L_z=\{y\notin\{u,v\}:s_y(u,v)\le s_z(u,v)\}$; other vertices $z$ do not keep $\{u,v\}$.
If $z$ keeps $\{u,v\}$, then no element of $X$ lies in $L_z$, since $u,v\notin X$.
For independent draws this has probability $(1-|L_z|/n)^{|X|}$, and for a uniform $|X|$-subset at most that.
If we sort $V\setminus\{u,v\}$ by $s_y(u,v)$, the $j$-th vertex has $|L_z|\ge j$, so
\[
\Pr_{X,z}\bigl[\{u,v\}\in\Delta(X,B,z)\bigr]\le\frac1n\sum_{j\ge1}\Bigl(1-\frac jn\Bigr)^{|X|}\le\frac1n\int_0^n\Bigl(1-\frac yn\Bigr)^{|X|}\,dy=\frac1{|X|+1},
\]
using that $(1-y/n)^{|X|}$ is decreasing in $y$.
Summing over the $\binom{|B|}2$ pairs gives the claim.
\end{proof}

The bound is tight up to a factor $1-O(|X|/n)$.
If the $n-2$ apexes of every pair have distinct finite prices and $X$ consists of independent draws, a pair outside $X$ is kept with probability $\frac1n\sum_{j=1}^{n-2}(1-\frac jn)^{|X|}\ge\frac1n\int_1^{n-1}(1-\frac yn)^{|X|}dy$, which is at least $\bigl((1-\frac1n)^{|X|+1}-n^{-|X|-1}\bigr)/(|X|+1)$.

\subsection{Kept-set rules and the learning graph}
\label{sec:clm}

\Cref{lem:decomp,lem:codegree} are all that the learning graph of Carette, Lauri\`ere and Magniez needs from the input, and \Cref{sec:lower} uses the same learning graph for other predicates, so we state the result for a general rule, with a codegree bound that may be weaker by a factor $\theta$.
Let $P(e;\beta)$ be a predicate of a weight $e\in\Sigma$ and a multiset $\beta=\{b_1,b_2\}$ of two weights in $\Sigma$, and write $\beta_z(u,v)$ for the multiset $\{\omega(z,u),\omega(z,v)\}$.
A triple $(u,v,z)$ of distinct vertices is a \emph{witness} if $P(\omega(u,v);\beta_z(u,v))$ holds, and $F_P(\omega)=1$ if a witness exists.
For $P(e;\beta)\iff e+b_1+b_2\le t$ the witnesses are the light triangles with a chosen base pair, and $F_P=f_t$.

\begin{definition}[Kept-set rule]
\label{def:rule}
A \emph{kept-set rule} for $P$ assigns to all $X,Y\subseteq V$ and $z\in V$ a set $\Delta(X,Y,z)$ of pairs $\{u,v\}\subseteq Y\setminus X$ with the following properties, for every weight function $\omega$.
\begin{enumerate}[label=(R\arabic*),leftmargin=*,itemsep=0pt]
\item (Locality.) Every kept pair has $z\notin\{u,v\}$, and whether $\{u,v\}\in\Delta(X,Y,z)$ depends only on $u$, $v$, $z$, $X$, the weights $\omega(x,u)$ and $\omega(x,v)$ for $x\in X$, and $\beta_z(u,v)$; in particular it does not depend on $Y$, so heredity~\eqref{eq:heredity} holds.
\item (Decomposition.) If no witness has a vertex in $X$, then $\{u,v\}\in\Delta(X,V,z)$ for every witness $(u,v,z)$.
\item (Codegree.) For every $B\subseteq V$ and $1\le k\le n$, if $X$ is a uniform $k$-subset of $V$ and $z$ a uniform vertex independent of $X$, then $\mathbb{E}\,|\Delta(X,B,z)|\le\theta|B|^2/k$.
\end{enumerate}
We call $\theta\ge1$ the \emph{codegree factor} of the rule.
\end{definition}

\begin{restatable}{proposition}{propkeptrule}
\label{prop:kept-rule}
If a predicate $P$ has a kept-set rule with codegree factor $\theta\le n^{1/3}$, then $\Q(F_P)=O(\theta^{1/4}n^{5/4})$, with a constant that depends neither on $\Sigma$ nor on $P$ nor on $\theta$.
\end{restatable}

The proof in \Cref{app:lg} builds the adaptive learning graph of Carette, Lauri\`ere and Magniez~\cite[Figure~2]{carette2020extended} with the kept set of the rule in place of theirs.
It is an OR over all samples $X$ of size about $\sqrt n$; inside, either a witness meets $X$, or a walk-like composition over sets $A$ of about $n^{3/4}$ vertices loads the weights between $X$ and $A$, an OR over the apex $z$ follows, a second composition over sets $B\subseteq A$ of about $\sqrt n$ vertices loads the weights between $z$ and $B$, and a last OR loads one kept pair.
\Cref{lem:lg-bound} gives the complexity for all sizes of $X$, $A$ and $B$, and~(R3) makes it $O(\theta^{1/4}n^{5/4})$ for $|X|\approx\sqrt{\theta n}$, $|A|\approx n^{3/4}\theta^{-1/4}$ and $|B|\approx\sqrt n$.
The appendix also states and proves, for every finite alphabet, the two composition rules of Carette, Lauri\`ere and Magniez that the construction uses, so that the proof can be checked without their paper.

\begin{remark}
\label{rem:clm}
The unweighted application in~\cite{carette2020extended} uses two hypotheses in a slightly different form from the one stated there (\Cref{lem:clm-remarks}).
Their Theorem~4.2 assumes that the loaded set of the routed pair is a $1$-certificate, which fails in their application for every input, while its proof uses only that each inner learning graph has a flow for every set that contains the routed pair; this is hypothesis~(J) of \Cref{lem:johnson}.
Their component $F_X$ computes ``some kept pair closes a triangle'', our $g_X$, rather than ``some triangle avoids $X$''; the two differ on $K_4$ with $|X|=1$.
Their final bound is not affected.
\end{remark}

\thmthreshold*

\begin{proof}[Proof of the decision part]
Take $P(e;\beta)\iff e+b_1+b_2\le t$, so that $F_P=f_t$, and the kept set of \Cref{sec:kept}.
Property~(R1) holds by the definition, (R2) is \Cref{lem:decomp}, and (R3) with $\theta=1$ is \Cref{lem:codegree}, since $\binom{|B|}2/(k+1)\le|B|^2/k$.
\Cref{prop:kept-rule} gives $\Q(f_t)=O(n^{5/4})$ with a constant that depends neither on $\Sigma$ nor on $t$.
\end{proof}

The finding part is proved in \Cref{sec:mwt}.

\subsection{A second proof through Le Gall's algorithm}
\label{sec:legall}

Le Gall's algorithm~\cite[Section~4]{legall2014triangle} also carries over, with polylogarithmic factors.
It uses the graph through four facts: every triangle that avoids $X$ has its base pair in the kept set of its apex, a random $X$ makes all kept sets small with high probability (his Lemma~4.1), heredity, and the cost $O(1)$ of each membership test and of the final check.
The last two hold for every predicate of the pair and the apex, \Cref{lem:decomp} gives the first for thresholds, and \Cref{lem:kgood} below gives the second for every weighting.
We state the weighted forms of his Proposition~4.1 and Theorem~1.1 and list what changes.
Following Le Gall~\cite[Definition~4.1]{legall2014triangle}, call a multiset $X$ \emph{$\kappa$-good} if $\sum_{z\in V}|\Delta(X,Y,z)|\le|Y|^2n^{1-\kappa}$ for all $Y\subseteq V$.

\begin{lemma}[Weighted form of~{\cite[Lemma~4.1]{legall2014triangle}}]
\label{lem:kgood}
Let $0\le\kappa\le1$ and let $X$ consist of $\lceil3n^\kappa\ln n\rceil$ vertices drawn uniformly and independently from $V$.
Then $X$ is $\kappa$-good with probability at least $1-1/n$, for every weight function.
\end{lemma}

\begin{proof}
Fix a pair $\{u,v\}$, let $c_X(u,v)$ be the number of $z\in V$ with $s_z(u,v)<m_X(u,v)$, and put $r=\lceil n^{1-\kappa}\rceil$, so $r-1<n^{1-\kappa}$.
A vertex $z\in\{u,v\}$ has $s_z(u,v)=\infty$ and is not counted, so $c_X(u,v)\le n-2$; if $r\ge n-1$ this already gives $c_X(u,v)<n^{1-\kappa}$.
Otherwise sort $V\setminus\{u,v\}$ by $s_z(u,v)$, breaking ties by vertex name, and let $F$ be the first $r$ vertices.
If $X$ contains some $x\in F$, then every counted $z$ has $s_z(u,v)<m_X(u,v)\le s_x(u,v)$, so $z$ comes strictly before $x$, and $c_X(u,v)\le r-1<n^{1-\kappa}$.
The probability that no draw lands in $F$ is at most $(1-n^{-\kappa})^{3n^\kappa\ln n}\le n^{-3}$.
A union bound over fewer than $n^2/2$ pairs shows that, with probability at least $1-1/n$, every pair has $c_X(u,v)<n^{1-\kappa}$, and then $\sum_z|\Delta(X,Y,z)|\le\sum_{\{u,v\}\subseteq Y}c_X(u,v)\le|Y|^2n^{1-\kappa}$ for every $Y$.
\end{proof}

Le Gall takes $3n^\kappa\log n$ samples; we round up and use the natural logarithm so that the bound $n^{-3}$ is exact.
The lemma rests on the random choice of $X$: a set $X$ fixed in advance can be defeated by giving its pairs large weights.
For a set $A$ of vertices, let $\mathrm{Tab}(A)$ be the table of weights $\omega(v,x)$ for $v\in A$ and $x\in X$.
It determines $m_X(u,v)$ for every pair of $A$, and then membership of a pair $\{u,v\}$ of $A$ in $\Delta(X,A,z)$ costs the two queries $\omega(z,u)$ and $\omega(z,v)$, exactly as Le Gall's test ``$\{u,z\}$ and $\{v,z\}$ are edges''.
Call $A$ \emph{marked} if some $z\in V$ and $\{u,v\}\in\Delta(X,A,z)$ have $\omega(u,v)+s_z(u,v)\le t$.

\begin{proposition}[Weighted form of~{\cite[Proposition~4.1]{legall2014triangle}}]
\label{prop:legall-check}
Let $\alpha,\kappa\in(0,1)$ be constants and let $X$ be a known $\kappa$-good multiset of at most $\lceil3n^\kappa\ln n\rceil$ vertices.
Given $A$ of size $\lceil n^\alpha\rceil$ and the table $\mathrm{Tab}(A)$, a quantum algorithm decides with probability at least $2/3$ whether $A$ is marked, using $\Ot(n^{1/2+\kappa}+n^{1/2+2\alpha/3}+n^{1/2+\alpha-\kappa/2})$ queries.
\end{proposition}

\begin{proof}
We go through Le Gall's Section~4.2 in order.
His Lemma~4.2 estimates $|\Delta_G(X,A,z)|$ by sampling pairs of $A$ and testing membership; we use the two-query test for $\Delta(X,A,z)$, and his proof uses only that a uniform pair passes with probability $|\Delta(X,A,z)|/\binom{|A|}2$, so it holds without change.
His Lemma~4.3 writes $|\Delta_G(X,B,z)|$ as a sum of membership indicators and uses only~\eqref{eq:heredity}, so it also holds without change.
For a fixed apex $z$, the inner walk on subsets $B\subseteq A$ of size $\lceil n^{2\alpha/3}\rceil$ stores $\omega(v,z)$ for $v\in B$, which with $\mathrm{Tab}(A)$ determines $\Delta(X,B,z)$ and every $s_z$ on $B$ with no further query; set-up and update cost $\lceil n^{2\alpha/3}\rceil$ and $2$.
A state is marked when some $\{u,v\}\in\Delta(X,B,z)$ has $\omega(u,v)\le t-s_z(u,v)$, which is checked by Grover search over the known set $\Delta(X,B,z)$ with one query per element when $|\Delta(X,B,z)|$ is below the cap of his proof, and with no query otherwise.
His test is ``$\{u,v\}$ is an edge'', also one query, so his bound $\Ot(n^\kappa+n^{2\alpha/3}+n^{\alpha-\kappa/2}+\sqrt{|\Delta(X,A,z)|})$ for one apex holds.
The variable-time search over $z$ (\Cref{fact:variable-time}) costs $\Ot(\sqrt{\sum_zQ(z)^2})$, and $\kappa$-goodness with $Y=A$ gives $\sum_z|\Delta(X,A,z)|\le n^{2\alpha+1-\kappa}$.
Bad random strings in his Lemma~4.2 are handled as in his proof, by stopping at the query budget.
\end{proof}

\begin{theorem}[Weighted form of~{\cite[Theorem~1.1]{legall2014triangle}}]
\label{thm:legall-weighted}
For every finite $\Sigma\subset\mathbb{R}\cup\{\infty\}$ and every real $t$, a light triangle can be found, if one exists, with $\Ot(n^{5/4})$ quantum queries.
\end{theorem}

\begin{proof}
Fix $\alpha=3/4$ and $\kappa=1/2$, and draw $X$ as in \Cref{lem:kgood}.
First run Grover search over $X\times\binom V2$ for a light triangle through $X$, with three queries per candidate, at cost $O(\sqrt{n^{2+\kappa}\log n})$, and output one if found.
Otherwise run the quantum walk of Magniez, Nayak, Roland and Santha~\cite{magniez2011search} on $\lceil n^\alpha\rceil$-subsets $A$ of $V$ with data $\mathrm{Tab}(A)$, as in Le Gall's Theorem~2.2~\cite{legall2014triangle}, with set-up cost $\Ot(n^{\alpha+\kappa})$ and update cost $\Ot(n^\kappa)$; its marked states are the marked sets, checked by \Cref{prop:legall-check}.
A marked $A$ yields a light triangle by the converse part of \Cref{lem:decomp}.
If some light triangle $\{u,v,z\}$ exists and none meets $X$, then $\{u,v\}\in\Delta(X,V,z)$ by \Cref{lem:decomp}, and by~\eqref{eq:heredity} every $A$ that contains $u$ and $v$ is marked, a fraction $\Omega(n^{2(\alpha-1)})$ of the states, as in his proof.
On a marked $A$, Grover search over $V\times\binom A2$ outputs a light triangle with $O(n^{1/2+\alpha})$ queries.
The algorithm stops when it has made as many queries as the bound below allows; this happens only if $X$ is not $\kappa$-good, an event of probability at most $1/n$ that costs at most $1/n$ in success probability.
The total is
\[
\Ot\bigl(n^{1+\kappa/2}+n^{1/2+\alpha}+n^{\alpha+\kappa}+n^{1-\alpha/2+\kappa}+n^{3/2}(n^{\kappa-\alpha}+n^{-\alpha/3}+n^{-\kappa/2})\bigr),
\]
which is Le Gall's expression; its seven exponents at $\alpha=3/4$ and $\kappa=1/2$ are $5/4$, $5/4$, $5/4$, $9/8$, $5/4$, $5/4$ and $5/4$.
Every query returns one element of $\Sigma$ and is used in one comparison or one sum, so nothing depends on $\Sigma$ or $t$.
\end{proof}

\subsection{Finding, minimum weight and negative triangles}
\label{sec:mwt}

The first tool turns a decision algorithm for triangles into a finding algorithm.

\begin{lemma}
\label{lem:find}
Let $\mathcal{T}$ be a set of vertex triples, let $\gamma>0$ be a constant, and let $K\ge1$.
Suppose that for every $U\subseteq V$, a bounded-error quantum algorithm decides whether $U$ contains a triple of $\mathcal{T}$ using at most $K|U|^\gamma$ queries.
Then a triple of $\mathcal{T}$ contained in $V$, if one exists, can be found using $O(Kn^\gamma)$ queries, with bounded error, where the constant depends only on $\gamma$.
\end{lemma}

\begin{proof}
We maintain a set $U$, initially $V$, that contains a triple of $\mathcal{T}$.
While $|U|\ge 16$, we split $U$ into four parts whose sizes differ by at most one.
A triple meets at most three of the parts, so the union of some three parts still contains a triple of $\mathcal{T}$.
At level $i$ of the recursion, we test the four unions of three parts, each with error at most $1/(40(i+1)^2)$, which costs $O(\log(i+2))$ repetitions and a majority vote per test.
We continue with the first union that tests positive.
When $|U|<16$, we query all $O(1)$ pairs within $U$ and output a triple of $\mathcal{T}$.

If every test is correct, the invariant holds at every level, and the output is correct.
By a union bound, some test fails with probability at most $\sum_{i\ge 0}4/(40(i+1)^2)=\pi^2/60<1/6$.
A union of three parts has at most $3\lceil|U|/4\rceil\le 3|U|/4+9/4$ vertices, so at level $i$ we have $|U|\le(3/4)^in+9$, and the cost is $\sum_{i\ge0}O\bigl(K((3/4)^in+9)^\gamma\log(i+2)\bigr)=O(Kn^\gamma)$, because the series $\sum_i(3/4)^{\gamma i}\log(i+2)$ converges and there are $O(\log n)$ levels.
\end{proof}

\begin{proof}[Proof of the finding part of \Cref{thm:threshold}]
Let $\mathcal T$ be the set of light triangles.
A set $U$ contains a triple of $\mathcal T$ exactly when the restriction of $\omega$ to $\binom U2$ satisfies $f_t$, which the decision algorithm on $|U|$ vertices decides with $O(|U|^{5/4})$ queries.
\Cref{lem:find} with $\gamma=5/4$ finds a light triangle with $O(n^{5/4})$ queries.
\end{proof}

For the minimum weight, the noisy binary search of Feige, Raghavan, Peleg and Upfal~\cite{feige1994noisy} finds a threshold among $b$ values with $O(\log b)$ comparisons that are each correct with probability $2/3$.
In our setting a positive answer comes with a triangle that can be checked, and the next lemma is a simpler search for this case that also returns a triangle of minimum weight; its backtracking idea is that of Feige et al.

\begin{lemma}[Binary search with one-sided errors]
\label{lem:onesided}
Let $W^\ast$ be unknown, with $W^\ast\in\{w_0,\dots,w_1\}\cup\{\infty\}$ for integers $w_0\le w_1$.
Suppose that for every integer $t\le w_1$ a randomised test $\mathrm{Test}(t)$ either answers ``no'' or returns an integer $w$ with $W^\ast\le w\le t$ together with a certificate of $W^\ast\le w$.
It returns no integer when $W^\ast>t$, and when $W^\ast\le t$ it returns one with probability at least $2/3$, independently of all earlier tests.
Then $O(\log(w_1-w_0+2))$ tests find $W^\ast$, together with a certificate when $W^\ast<\infty$, with probability at least $5/6$.
\end{lemma}

\begin{proof}
Write $W^\ast=w_1+1$ when $W^\ast=\infty$.
The algorithm keeps an integer $h$, initially $w_1+1$, with the certificate that produced it, and a stack of integers $w_0=\ell_1<\dots<\ell_s$ whose top $\ell=\ell_s$ is the current lower end; initially the stack is $(w_0)$.
A round does the following.
\begin{enumerate}[label=(\arabic*),leftmargin=*,itemsep=0pt]
\item If $\ell>w_0$, run $\mathrm{Test}(\ell-1)$. If it returns $w$, set $h:=\min\{h,w\}$, keeping the certificate, pop the stack, and end the round.
\item Otherwise, if $\ell<h$, let $\mu=\ell+\lceil(h-\ell+1)/2\rceil-1$, so that $\ell\le \mu\le h-1$, and run $\mathrm{Test}(\mu)$. If it returns $w$, set $h:=w$; if it answers ``no'', push $\mu+1$.
\end{enumerate}
After $R=18\lceil\log_2(w_1-w_0+2)\rceil$ rounds the algorithm outputs $h$, or $\infty$ if $h=w_1+1$.
In step~(1) the stack has at least two entries, since $\ell>w_0$.
Each round makes at most two tests, so there are at most $36\lceil\log_2(w_1-w_0+2)\rceil$ tests.

Tests do not return wrong bounds, so $W^\ast\le h$ holds throughout, and $h$ does not increase.
Let $g$ be the largest stack entry that is at most $W^\ast$ (the bottom entry $w_0$ qualifies), let $\beta$ be the number of entries larger than $W^\ast$, and put $\Phi=\lceil\log_2(h-g+1)\rceil+\beta$.
The stack increases from bottom to top, so the entries larger than $W^\ast$ are the top $\beta$ entries.
Call the state \emph{good} if $\beta=0$, that is, $\ell=g\le W^\ast$.
Then $\Phi\ge0$, and $\Phi=0$ exactly when the state is good and $h=\ell$, which forces $h=W^\ast$; from then on $h=W^\ast$, because $h$ does not increase and stays at least $W^\ast$.
We use that $\lceil\log_2\lceil\lambda/2\rceil\rceil=\lceil\log_2\lambda\rceil-1$ for every integer $\lambda\ge2$.

We claim that a round started with $\Phi>0$ decreases $\Phi$ by at least $1/3$ in expectation, given the past.
Suppose first that the state is good, and let $\lambda=h-\ell+1\ge2$.
Step~(1) returns nothing, since $\ell-1<W^\ast$.
If $W^\ast\le \mu$, then with probability at least $2/3$ the new $h$ lies in $[W^\ast,\mu]$, the new $\lambda$ is at most $\mu-\ell+1=\lceil\lambda/2\rceil$ and $\Phi$ drops by at least $1$; otherwise $\mu+1>W^\ast$ is pushed and $\Phi$ grows by exactly $1$.
If $W^\ast>\mu$, the test answers ``no'', $\mu+1\le W^\ast$ is pushed, and the new $\lambda=h-\mu=\lfloor\lambda/2\rfloor$ makes $\Phi$ drop by at least $1$.
Suppose now that the state is not good, so $\ell-1\ge W^\ast$.
With probability at least $2/3$ step~(1) returns, $h$ does not increase, $g$ is unchanged, and the popped entry is larger than $W^\ast$, so $\Phi$ drops by at least $1$.
Otherwise step~(2) lowers $h$, pushes one entry, or does nothing, and $\Phi$ grows by at most $1$.
In both cases the expected change is at most $-2/3+1/3=-1/3$.

Let $\Phi_i$ be the value after $i$ rounds and $\tau$ the first $i$ with $\Phi_i=0$.
By the claim, $Y_i=\Phi_{\min\{i,\tau\}}+\min\{i,\tau\}/3$ is a supermartingale, so $\mathbb{E}\,Y_R\le\Phi_0=\lceil\log_2(w_1-w_0+2)\rceil$.
Since $\Phi\ge0$, $Y_R\ge\min\{R,\tau\}/3$, hence $\mathbb{E}\min\{R,\tau\}\le3\Phi_0$ and $\Pr[\tau\ge R]\le3\Phi_0/R=1/6$.
If $\tau<R$, the output is $W^\ast$ with its certificate.
\end{proof}

\cormwt*

\begin{proof}
(a) The minimum triangle weight $W^\ast$ lies in $\{3,\dots,3M\}\cup\{\infty\}$.
For an integer $t\le3M$, the test $\mathrm{Test}(t)$ runs the finding algorithm of \Cref{thm:threshold} once and checks the returned triple with three queries; if it is a triangle of weight $w\le t$, the test returns $w$ with the triangle as certificate.
The test returns no weight when $W^\ast>t$, and returns one with probability at least $2/3$ when $W^\ast\le t$, with fresh randomness each time.
\Cref{lem:onesided} with $w_0=3$ and $w_1=3M$ finds $W^\ast$ and a triangle of weight $W^\ast$ with probability at least $5/6$ using $O(\log M)$ tests, that is, $O(n^{5/4}\log M)$ queries.

(b) With integer weights, a triangle is negative exactly when its weight is at most $-1$, so negative triangle is $f_{-1}$ over the finite set $\Sigma=\{-M,\dots,M\}\cup\{\infty\}$, and \Cref{thm:threshold} applies.

(c) Given a directed weight function $D$ with $D(v,v)=\infty$, let $H$ be the undirected graph on $V\times\{1,2,3\}$ with $\omega_H((x,1),(y,2))=D(x,y)$, $\omega_H((y,2),(z,3))=D(y,z)$, $\omega_H((z,3),(x,1))=D(z,x)$, and $\infty$ inside each part.
Every triangle of $H$ has one vertex in each part, so it is $(x,1),(y,2),(z,3)$ with weight $D(x,y)+D(y,z)+D(z,x)$, and a finite weight forces $x$, $y$ and $z$ to be distinct.
Hence the light triangles of $H$ are exactly the light directed triangles $x\to y\to z\to x$ of $D$, and each query to $H$ costs at most one query to $D$.
\Cref{thm:threshold} on $3n$ vertices and the arguments of (a) and (b) give the directed statements.
\end{proof}

\section{A lower bound, and where the method stops}
\label{sec:lower}

\subsection{The lower bound}

Unweighted triangle detection sits inside the threshold problem with two weights.

\begin{proposition}
\label{prop:embed}
Let $a<b$ be reals and let $3a\le t<2a+b$.
Map an unweighted graph $G$ to $\omega_G$ with weight $a$ on edges and $b$ on non-edges.
Then $G$ has a triangle if and only if $f_t(\omega_G)=1$, and a query to $\omega_G$ costs one query to $G$.
\end{proposition}

\begin{proof}
A triangle of $G$ has weight $3a\le t$ under $\omega_G$.
A triangle that contains a non-edge of $G$ has weight at least $2a+b>t$.
The value $a$ or $b$ of a pair is read off one query to $G$.
\end{proof}

The cases we use are $(a,b,t)=(1,2,3)$ for \MWT{} with $M=2$, $(1,\infty,3)$, and $(-1,2,-1)$ for negative triangle.

\begin{corollary}
\label{cor:mwt-lower}
Deciding whether a graph with weights in $\{1,2\}$ has a triangle of weight $3$ requires $\Omega(n^{13/12})$ quantum queries, and so does computing the minimum weight of a triangle for every $M\ge2$; negative triangle with weights in $\{-1,2\}$ requires $\Omega(n^{13/12})$ quantum queries.
\end{corollary}

\begin{proof}
By \Cref{prop:embed} with $(a,b,t)=(1,2,3)$, an algorithm for ``$\MWT\le3$'' with weights in $\{1,2\}$ detects triangles in the unweighted graph with the same number of queries, and so does an algorithm for the minimum weight of a triangle, since that weight is $3$ exactly when a triangle exists.
For negative triangle we use $(a,b,t)=(-1,2,-1)$.
Triangle detection on $n$ vertices requires $\Omega(n^{13/12})$ quantum queries: Cornelissen, Gilani and Zhou prove this for finding~\cite[Theorem~1.1]{cornelissen2026triangle} and state the consequence for detection after their Theorem~1.1, through the equivalence of finding and detection up to a constant factor~\cite[Lemma~3.4]{cornelissen2026cycle}, which~\cite{cornelissen2026triangle} cites as Lemma~23 of an earlier version.
\end{proof}

For constant $M$, \MWT{} and unweighted triangle detection are equivalent up to constant factors: one direction is \Cref{prop:embed}, and the other is \Cref{cor:mwt}.

\subsection{Predicates of bounded width}
\label{sec:chain}

The proof of \Cref{thm:threshold} uses one feature of the threshold: the set of good apex weights for a pair shrinks as the weight of the pair grows.
For a predicate $P$ as in \Cref{sec:clm}, the \emph{slice} of a weight $e$ is $D_e=\{\beta:P(e;\beta)\}$, and dually, for a multiset $\beta$ of two weights, let
\[
I(\beta)=\{e\in\Sigma:P(e;\beta)\}
\]
be the set of pair weights that $\beta$ completes to a witness.
For the threshold, $D_e=\{\beta:b_1+b_2\le t-e\}$ and $I(\beta)=\{e:e\le t-b_1-b_2\}$, and both families are chains under inclusion.
For the exact sum $s$ with weights in $[M]\cup\{\infty\}$, $I(\beta)=\{s-b_1-b_2\}\cap[M]$ is empty or a single weight, and distinct singletons are incomparable.

\begin{definition}[Width]
\label{def:width}
The \emph{width} $w(P)$ of $P$ is the least number of chains under inclusion that cover the nonempty sets $I(\beta)$.
\end{definition}

If $w(P)=0$, no $I(\beta)$ is nonempty and $F_P$ is constantly $0$.
Thresholds have width $1$, and so do ``$e+\max\beta\le t$'' and ``$g(e)\le h(b_1+b_2)$'' for all functions $g$ and $h$.
Exact sums over $[M]$ have width at most $M$, the number of weights $e\in[M]$ with $s-e\in\{2,\dots,2M\}$.

\begin{theorem}
\label{thm:width}
Let $P$ have width $w$ with $1\le w\le n^{1/3}$.
Then $F_P$ can be decided, and a witness found if one exists, with $O(w^{1/4}n^{5/4})$ quantum queries, with a constant that depends neither on $\Sigma$ nor on $P$ nor on $w$.
\end{theorem}

The proof, in \Cref{sec:app-width}, uses a kept set ordered by inclusion instead of by price: an apex $z$ keeps $\{u,v\}$ when no sampled vertex $x$ has $I(\beta_x(u,v))\supseteq I(\beta_z(u,v))$.
The decomposition goes through as in \Cref{lem:decomp}, since a sampled $x$ with a larger set would complete $\{u,v\}$ to a witness through $X$.
The codegree bound loses a factor $w$, because the rank argument of \Cref{lem:codegree} now runs once on each chain, and this factor cannot be removed for this rule.
With $|X|\approx\sqrt{wn}$ and $|A|\approx n^{3/4}w^{-1/4}$, \Cref{prop:kept-rule} gives the bound.

\begin{corollary}
\label{cor:exact-width}
Let the weights lie in $[M]\cup\{\infty\}$ with $M\le n^{1/3}$, and let $s$ be an integer.
Then a triangle of weight exactly $s$ can be detected, and found if one exists, with $O(n^{5/4}M^{1/4})$ quantum queries.
\end{corollary}

\begin{proof}
The width $w$ of the exact sum $s$ is at most $M$.
If $w=0$, for instance when $s\notin\{3,\dots,3M\}$, no triangle has weight $s$, and the answer needs no query.
Otherwise \Cref{thm:width} applies.
\end{proof}

The bound $O(n^{5/4}M^{1/4})$ is below the bound $O(Mn^{5/4})$ of \Cref{lem:pattern} for every $M\ge2$, and below the $O(n^{9/7})$ of the learning graph of Lee, Magniez and Santha for $M<n^{1/7}$.
No lower bound is known that separates exact sums from unweighted triangle detection for any $M\le n^{1/3}$; the best is $\Omega(n^{13/12})$, from \Cref{cor:mwt-lower}.

Width $1$ is the case of nested slices, in which the kept set can also be defined through a total preorder on multisets of two weights, as the price order does for thresholds.
A \emph{down-set} of a total preorder $\preceq$ is a set $D$ such that $\beta'\in D$ and $\beta\preceq\beta'$ imply $\beta\in D$.

\begin{lemma}[Chain criterion]
\label{lem:chain}
A family of subsets of a finite set consists of down-sets of one total preorder if and only if it is a chain under inclusion.
Moreover, the slices $D_e$ form a chain if and only if the sets $I(\beta)$ do.
\end{lemma}

\begin{proof}
The down-sets of a total preorder are nested: if $\beta\in D\setminus D'$ and $\beta'\in D'\setminus D$, then $\beta\preceq\beta'$ puts $\beta$ in $D'$ and $\beta'\preceq\beta$ puts $\beta'$ in $D$, and one of the two holds.
Conversely, let the family $\{D_e\}$ be a chain, and let $\beta\preceq\beta'$ if $I(\beta)\supseteq I(\beta')$.
The sets $I(\beta)$ are nested, since $e\in I(\beta)\setminus I(\beta')$ and $e'\in I(\beta')\setminus I(\beta)$ would put $\beta$ in $D_e\setminus D_{e'}$ and $\beta'$ in $D_{e'}\setminus D_e$; so $\preceq$ is a total preorder.
If $\beta'\in D_e$ and $\beta\preceq\beta'$, then $e\in I(\beta')\subseteq I(\beta)$, so $\beta\in D_e$.
The same argument with the roles of $e$ and $\beta$ exchanged shows that nested sets $I(\beta)$ give nested slices.
\end{proof}

Hence a predicate has width at most $1$ if and only if its slices are the down-sets of one total preorder, and for such predicates \Cref{thm:width} gives $O(n^{5/4})$.

\subsection{Exact sums}
\label{sec:exact}

For $a,b\in[M]$ and an integer $t$, let $H_{a,b,t}$ be the tripartite graph on three copies $V^1,V^2,V^3$ of $V$ with an edge $x^1y^2$ if $x\ne y$ and $\omega(x,y)=a$, an edge $y^2z^3$ if $y\ne z$ and $\omega(y,z)=b$, and an edge $x^1z^3$ if $x\ne z$ and $\omega(x,z)=t-a-b$.

\begin{lemma}[Weight classes]
\label{lem:pattern}
With weights in $[M]\cup\{\infty\}$, a graph has a triangle of weight exactly $t$ if and only if $H_{a,b,t}$ has a triangle for some $(a,b)\in[M]^2$.
Exact weight $t$ can therefore be decided with $O(Mn^{5/4})$ quantum queries.
\end{lemma}

\begin{proof}
The graph $H_{a,b,t}$ has no edges inside a part, so every triangle has the form $x^1y^2z^3$; the conditions $x\ne y$, $y\ne z$ and $x\ne z$ make the three vertices distinct, and the edge conditions give a triangle of weight $a+b+(t-a-b)=t$.
Conversely, for a triangle $\{x,y,z\}$ of weight $t$ put $a=\omega(x,y)$ and $b=\omega(y,z)$.
An entry $\infty$ fails every condition.
For the cost, each query to $H_{a,b,t}$ is answered, coherently in $(a,b)$, with two queries to $\omega$: one writes the weight into a clean register and one erases it.
Triangle detection on $3n$ vertices costs $O(n^{5/4})$ queries~\cite[Theorem~5.1]{carette2020extended}, and search with bounded-error inputs over the $M^2$ pairs $(a,b)$ (\Cref{lem:min-finding}) makes $O(M)$ invocations.
\end{proof}

\Cref{lem:pattern} is a black-box reduction to unweighted detection, so it fits the setting of \Cref{sec:blackbox}, and its bound beats $O(n^{9/7})$ only for $M<n^{1/28}$; \Cref{cor:exact-width} supersedes it for $M\le n^{1/3}$.
For every alphabet, Li and Li give a deterministic algorithm with $O(n^{9/7})$ queries that finds a triangle of a given weight when there is at most one~\cite{li2025derandomization}.
At large alphabets exact sums and thresholds separate.

\begin{corollary}
\label{cor:exact-sum}
For alphabet $\{0,\dots,q-1\}$ with $q\ge2\binom n3$, for every large enough $n$ one of the exact-sum predicates ``some triangle has weight $s$'' with $s\in\{q,2q\}$ requires $\Omega(n^{9/7}/\sqrt{\log n})$ quantum queries, while every threshold predicate costs $O(n^{5/4})$.
\end{corollary}

\begin{proof}
The triangle-sum problem of Belovs and Rosmanis asks, for weights in $\{0,\dots,q-1\}$, whether some triangle has weight divisible by $q$.
For $q\ge2\binom n3$ it requires $\Omega(n^{9/7}/\sqrt{\log n})$ queries~\cite{belovs2014power}: their Theorem~5, which generalises the adversary bound of Belovs and \v{S}palek for $k$-sum~\cite{belovs2012ksum}, bounds the query complexity of every function whose $1$-certificates carry orthogonal arrays over an alphabet of size at least twice the number of certificates by the learning graph complexity of the certificate structure, their Proposition~13 gives $\Omega(n^{9/7}/\sqrt{\log n})$ for the triangle structure, and the end of their Section~4 states the consequence.
A sum of three weights lies in $[0,3q-3]$, so the triangle-sum problem is the OR of the exact sums $0$, $q$ and $2q$, and $\Q(g_1\vee g_2\vee g_3)=O(\Q(g_1)+\Q(g_2)+\Q(g_3))$.
A triangle of weight $0$ has three edges of weight $0$, so the exact sum $0$ is triangle detection on the edges of weight $0$ and costs $O(n^{5/4})$.
Hence, for large $n$, one of the exact sums $q$ and $2q$ needs $\Omega(n^{9/7}/\sqrt{\log n})$ queries.
The threshold bound is \Cref{thm:threshold}.
\end{proof}

The lower bound is that of Belovs and Rosmanis, restated for exact sums, and the new part is the contrast with \Cref{thm:threshold}.
Over alphabets of size $q\ge2\binom n3$ the width of exact sums is far above $n^{1/3}$, so \Cref{thm:width} and \Cref{cor:exact-sum} do not meet; between $M=n^{1/7}$ and $q=2\binom n3$ the best known bounds are $O(n^{9/7})$ and $\Omega(n^{13/12})$.

\section{Black-box reductions to triangle detection}
\label{sec:blackbox}

Since \MWT{} and unweighted triangle detection share their known bounds up to the factor $\log M$, it is natural to ask for a reduction from $f_t$ to unweighted detection with overhead $\polylog(nM)$.
This section shows that the simplest kind of reduction cannot achieve this.
Throughout, $\Sigma=[M]\cup\{\infty\}$ and $t=M+2$.

\begin{definition}
\label{def:local}
A \emph{$1$-local OR reduction} for $f_t$ consists of graphs $H_1,\dots,H_K$, where $H_i$ has vertex set $[n_i]$ and each pair of $[n_i]$ is always an edge, never an edge, or an edge exactly when $\omega(e)\in S$ for one pair $e$ of $V$ and one set $S\subseteq\Sigma$, both depending on $i$ and on the pair.
It is \emph{correct} if, for every input $\omega$, $f_t(\omega)=1$ exactly when some $H_i(\omega)$ has a triangle.
\end{definition}

The weight-class graphs of \Cref{lem:pattern}, with ``$\le t-a-b$'' in place of ``$=t-a-b$'', form such a reduction with $K=M^2$ and $n_i=3n$.

\subsection{The barrier}

A set $B$ of inputs is a \emph{product set} if $B=\prod_eB_e$ for sets $B_e\subseteq\Sigma$, and $\omega\vee\omega'$ denotes the coordinatewise maximum of two inputs, with $\infty$ the largest value.

\begin{lemma}[Fooling set]
\label{lem:fooling}
Let $F$ be the set of inputs $\omega^{T,p}$ in which $T$ is a triangle of $K_n$, the three pairs of $T$ carry a triple $p\in[M]^3$ with $p_1+p_2+p_3=M+2$, and every other pair carries $\infty$.
Then $|F|=\binom n3\binom{M+1}2$, every member of $F$ is a yes-input of $f_t$, and for distinct $\omega,\omega'\in F$ the input $\omega\vee\omega'$ is a no-input.
Consequently a product set contained in $f_t^{-1}(1)$ contains at most one member of $F$.
\end{lemma}

\begin{proof}
There are $\binom{M+1}2$ triples of positive integers with sum $M+2$, and each entry is at most $M$ because the other two are at least $1$.
Each $\omega^{T,p}$ has exactly one triangle with finite weights, of weight $t$.
Let $\omega=\omega^{T,p}$ and $\omega'=\omega^{T',p'}$ be distinct.
If $T\ne T'$, the two triangles share at most one pair, and $\omega\vee\omega'$ is finite only on pairs finite in both, so it has no triangle of finite weight.
If $T=T'$, then $p\ne p'$, and on $T$ the maximum is at least $p$ in every coordinate and larger in one, so its weight exceeds $t$.
A product set that contains $\omega$ and $\omega'$ contains $\omega\vee\omega'$, since $(\omega\vee\omega')(e)\in\{\omega(e),\omega'(e)\}$ for every $e$.
\end{proof}

\begin{theorem}
\label{thm:blackbox}
Let $\Sigma=[M]\cup\{\infty\}$ and $t=M+2$.
Every correct $1$-local OR reduction for $f_t$ to graphs $H_1,\dots,H_K$, where $H_i$ has $n_i$ vertices, satisfies $\sum_{i\le K}\binom{n_i}{3}\ge\binom n3\binom{M+1}{2}$.
\end{theorem}

\begin{proof}
For a triangle $\tau$ of $H_i$ let $B_{i,\tau}$ be the set of inputs on which the three pairs of $\tau$ are edges of $H_i(\omega)$.
Each pair contributes no condition, an unsatisfiable condition, or a condition $\omega(e)\in S$, so $B_{i,\tau}$ is a product set.
Correctness says that $f_t^{-1}(1)$ is the union of the sets $B_{i,\tau}$; in particular each $B_{i,\tau}$ lies in $f_t^{-1}(1)$ and every member of $F$ lies in some $B_{i,\tau}$.
By \Cref{lem:fooling} each $B_{i,\tau}$ contains at most one member of $F$, and there are $\sum_i\binom{n_i}3$ sets $B_{i,\tau}$.
\end{proof}

For a single triangle ($n=3$) the bound is exact: the least number of product sets inside $f_t^{-1}(1)$ that cover its yes-inputs is $\binom{M+1}2$.
It is at least this number by \Cref{lem:fooling} with $n=3$.
For the other direction, the $\binom{M+1}2$ boxes $[1,a]\times[1,b]\times[1,c]$ with positive integers $a+b+c=M+2$ lie inside $f_t^{-1}(1)$, and they cover every yes-input, since a yes-input has finite weights with sum at most $M+2\le3M$ and can be raised one coordinate at a time to sum exactly $M+2$ with entries at most $M$.
The ancillary program checks this count for $M\le8$ by integer programming (\Cref{sec:code}).

\subsection{Tightness}

The bound of \Cref{thm:blackbox} is attained up to a constant factor by a single oracle graph.

\begin{proposition}
\label{prop:crt}
For integer weights in $[M]\cup\{\infty\}$ and every integer $t$, there is a single tripartite graph $H$ with $O(nM^{2/3})$ vertices, each of whose pairs reads at most one weight, such that $H$ has a triangle if and only if $f_t(\omega)=1$.
\end{proposition}

\begin{proof}
Let $\rho=\lceil M^{1/3}\rceil$, $\Pi_3=\{0,1,\dots,\rho(\rho+1)-1\}$, $\Pi_1=\rho\mathbb{Z}\cap(-\rho(\rho+1),M]$ and $\Pi_2=(\rho+1)\mathbb{Z}\cap(-\rho(\rho+1),2M]$.
Let $H$ be the tripartite graph on $(V\times\Pi_1)\cup(V\times\Pi_2)\cup(V\times\Pi_3)$ with edges
\begin{gather*}
(x,p)(z,r)\text{ if }\omega(x,z)\le p+r,\qquad(x,p)(y,q)\text{ if }\omega(x,y)\le q-p,\\
(y,q)(z,r)\text{ if }\omega(y,z)\le t-q-r .
\end{gather*}
A triangle of $H$ has the form $(x,p),(y,q),(z,r)$, and its three edges give $\omega(x,z)+\omega(x,y)+\omega(y,z)\le t$; all three weights are finite, so $x$, $y$ and $z$ are distinct and form a light triangle.
Conversely, let $\{x,y,z\}$ be light with $w_1=\omega(x,z)$, $w_2=\omega(x,y)$ and $w_3=\omega(y,z)$ in $[M]$, and put $d=w_1+w_2\in[2,2M]$.
Since $\gcd(\rho,\rho+1)=1$, the Chinese remainder theorem gives a unique $r\in\Pi_3$ with $r\equiv w_1\pmod\rho$ and $r\equiv d\pmod{\rho+1}$.
Put $p=w_1-r\in\Pi_1$ and $q=d-r\in\Pi_2$.
Then $p+r=w_1$, $q-p=w_2$ and $t-q-r=t-d\ge w_3$, so $(x,p),(y,q),(z,r)$ is a triangle.
For the size, $|\Pi_3|=\rho(\rho+1)$, $|\Pi_1|\le M/\rho+\rho+2$ and $|\Pi_2|\le2M/(\rho+1)+\rho+1$, and $M^{1/3}\le\rho\le M^{1/3}+1$ give at most $n(4M^{2/3}+5M^{1/3}+7)$ vertices.
\end{proof}

A single oracle graph of this size therefore suffices, and \Cref{thm:blackbox} is tight up to a constant factor.
To turn vertex counts into query costs we need a cost model.
Write $D(N)$ for the quantum query complexity of unweighted triangle detection on $N$ vertices, and charge a reduction the cost $\sqrt{\sum_iD(n_i)^2}$ of running its calls by variable-time search over $i\le K$ (\Cref{fact:variable-time}), up to logarithmic factors.

\begin{corollary}
\label{cor:blackbox-cost}
Suppose that $D(N)=\Theta(N^\gamma)$ for a constant $1\le\gamma\le3/2$, and that a call on $n_i$ vertices costs $D(n_i)$, whatever the structure of the oracle graph.
For every correct $1$-local OR reduction for $f_t$ we have $\sqrt{\sum_iD(n_i)^2}=\Omega(n^\gamma M^{2\gamma/3})$, while the single graph of \Cref{prop:crt} has $D(|V(H)|)=O(n^\gamma M^{2\gamma/3})$.
\end{corollary}

\begin{proof}
Put $\theta=2\gamma/3\le1$; for non-negative numbers $a_i$ we have $\sum_ia_i^\theta\ge(\sum_ia_i)^\theta$.
By \Cref{thm:blackbox}, $\sum_in_i^3\ge6\sum_i\binom{n_i}3\ge6\binom n3\binom{M+1}2\ge(1-o(1))n^3M^2/2$, where $o(1)$ tends to $0$ as $n$ grows.
Hence $\sum_in_i^{2\gamma}=\sum_i(n_i^3)^\theta\ge((1-o(1))n^3M^2/2)^{2\gamma/3}$, and taking square roots gives the first bound.
The second follows from $|V(H)|=O(nM^{2/3})$.
\end{proof}

In this cost model every such reduction loses a factor $\Omega(M^{2\gamma/3})$ against unweighted detection, and \Cref{prop:crt} loses no more; for $\gamma=5/4$ the loss is $M^{5/6}$, while \Cref{thm:threshold} loses nothing.
A minimisation over $K$ of $\sqrt K(M^2/K)^{\gamma/3}$ shows that one graph is the best choice for $\gamma<3/2$; at $\gamma=3/2$ all choices of $K$ cost the same.
The corollary bounds one way of running a reduction, and it is not a query lower bound for $f_t$: the oracle graphs read overlapping input pairs, and nothing proved here rules out evaluating the OR of the calls more cheaply.
The cost model also matters on its own terms, since an oracle graph in which most pairs are never edges is sparse, and triangle detection in sparse graphs can cost less than $D(n_i)$; the graph of \Cref{prop:crt} is tripartite.
\Cref{thm:blackbox} itself, the inequality on $\sum_i\binom{n_i}3$, needs no cost model.
It is proved for $t=M+2$ only, and it says nothing about reductions in which one oracle edge reads two input weights: the sets $B_{i,\tau}$ are then no longer product sets, and \Cref{lem:fooling} does not apply.

\subsection{Adaptivity, classical queries and randomness}

The barrier extends to adaptive reductions with one-sided acceptance and to reductions that make classical queries of their own.

\begin{proposition}
\label{prop:blackbox-ext}
\begin{enumerate}[label=(\alph*),leftmargin=*,itemsep=0pt]
\item Suppose a deterministic procedure makes oracle calls one at a time, each to a $1$-local graph that may depend on the answers so far, and accepts if and only if some call answers $1$.
If it computes $f_t$, then the calls it makes when every answer is $0$ satisfy the inequality of \Cref{thm:blackbox}.
\item Suppose in addition that it makes at most $Q_0$ classical queries to $\omega$, interleaved with the calls, and that the oracle graphs may depend on their answers.
Then the calls on the run where every classical query returns $\infty$ and every call answers $0$ satisfy $\sum_i\binom{n_i}3\ge(\binom n3-Q_0(n-2))\binom{M+1}2$.
\item If the procedure of (b) is randomised, accepts no no-input, and accepts every yes-input with probability at least $2/3$, then for some value of its random bits the calls on that run satisfy $\sum_i\binom{n_i}3\ge(\frac23\binom n3-Q_0(n-2))\binom{M+1}2$.
\end{enumerate}
\end{proposition}

\begin{proof}
Part (a) is (b) with $Q_0=0$.
For (b), follow the \emph{canonical run}, in which every classical query returns $\infty$ and every call answers $0$.
It queries a fixed set $E_0$ of at most $Q_0$ pairs and makes a fixed sequence of calls $H_1,\dots,H_K$; let $\mathcal{L}$ be the product set of inputs that are $\infty$ on $E_0$.
Every input in $\mathcal{L}$ follows the canonical run until some call answers $1$.
A no-input in $\mathcal{L}$ is not accepted, so it follows the whole run, and lies in no set $B_{i,\tau}$ of the canonical calls; hence each $B_{i,\tau}\cap\mathcal{L}$ is a product set inside $f_t^{-1}(1)$.
A yes-input in $\mathcal{L}$ is accepted, and the first call that answers $1$ on it is a canonical call, so it lies in some $B_{i,\tau}\cap\mathcal{L}$.
The members of $F$ whose triangle avoids $E_0$ lie in $\mathcal{L}$, and each pair lies in $n-2$ triangles, so $|F\cap\mathcal{L}|\ge(\binom n3-Q_0(n-2))\binom{M+1}2$.
\Cref{lem:fooling} applies inside $\mathcal{L}$, because $\omega\vee\omega'$ is $\infty$ on $E_0$ when $\omega$ and $\omega'$ are, and the count follows as in \Cref{thm:blackbox}.
For (c), fix the random bits; the resulting deterministic procedure accepts no no-input, so as in (b) its canonical product sets lie in $f_t^{-1}(1)$ and each accepted member of $F\cap\mathcal{L}$ lies in one of them, at most one per set.
For every choice of the bits, $|F\setminus\mathcal{L}|\le Q_0(n-2)\binom{M+1}2$, and by averaging some choice accepts at least $\frac23|F|$ members of $F$.
\end{proof}

Oracle graphs whose edges depend only on the order type of $\omega$, that is, on the relative order of all weights, cannot compute $f_t$ for $M\ge2$, whatever the number of calls and the rule that combines them.
Indeed, let $k=\lfloor(M+2)/3\rfloor+1$, so that $k\le M$ and $3k>M+2$; the inputs with weights $(1,1,1)$ and $(k,k,k)$ on one triangle and $\infty$ elsewhere have the same order type, and $f_t$ is $1$ on the first and $0$ on the second.
For $M=1$ the order type determines $f_3$.

Extending the barrier to all reductions would require a new lower bound.
A reduction that makes no oracle call at all is an algorithm for $f_t$, so a barrier against reductions that make $n^{13/12+\varepsilon}$ queries of their own would show $\Q(f_t)\ge n^{13/12+\varepsilon}$, above every known lower bound for $f_t$.
Sheffield, Vassilevska Williams and Xi meet the same obstacle for reductions between triangle problems in the time model, and restrict the reductions in another way~\cite{sheffield2026blackbox}.
The obstruction in \Cref{thm:blackbox} is specific to edge weights.
With weights on vertices, each oracle edge can be an original edge filtered by the weights of its endpoints, and Akmal and Fischer reduce node-weighted triangle problems to unweighted detection on few subgraphs~\cite{akmal2026nodeweighted}.

\section{Queries versus time for negative triangle}
\label{sec:time}

The query bound of \Cref{cor:mwt} cannot be matched in time under a standard conjecture.
This section makes that precise.

\paragraph{The time model.}
We count time in the circuit model: one- and two-qubit gates, oracle gates, and the steps of a classical word-RAM between circuits.
We also allow, at unit cost, the \emph{quantum random access gate} $|i,b,z_1\dots z_m\rangle\mapsto|i,z_i,z_1\dots z_{i-1}\,b\,z_{i+1}\dots z_m\rangle$ on a quantum memory $z$, as in Ambainis's model for element distinctness~\cite{ambainis2007distinctness} and in the work of Buhrman, Loff, Patro and Speelman, who note that the gate count then equals the time of a quantum random access machine up to logarithmic factors~\cite[Section~2.1]{buhrman2021limits}.
Following Ambainis, Buhrman, Leijnse, Patro and Speelman~\cite[Section~2]{ambainis2022matching}, the input is given through a bit oracle that returns one bit of one weight.

Let $\mathrm{NT}_{m,c}$ ask whether an $m$-vertex graph with integer weights in $[-m^c,m^c]\cup\{\infty\}$ has a triangle of negative weight.
An instance is written with $L=\lceil\log_2(2m^c+2)\rceil+1$ bits per weight, one code being reserved for $\infty$.
The \emph{weight oracle} maps $|i,j,z\rangle$ to $|i,j,z\oplus\omega(i,j)\rangle$, and the \emph{bit oracle} maps $|i,j,\ell,b\rangle$ to $|i,j,\ell,b\oplus x_{ij\ell}\rangle$, where $x_{ij\ell}$ is bit $\ell$ of the code of $\omega(i,j)$.
We write $\Q_w$ and $\Q_{\mathrm{bit}}$ for the query complexities with these oracles, and $\mathrm{Time}$ for time in the model above with the bit oracle as a gate.

\begin{lemma}
\label{lem:oracles}
For every function on these inputs, $\Q_w\le2\Q_{\mathrm{bit}}$, $\Q_{\mathrm{bit}}\le L\cdot\Q_w$ and $\mathrm{Time}\ge\Q_{\mathrm{bit}}$.
\end{lemma}

\begin{proof}
One call of the weight oracle is the product of the $L$ bit-oracle calls with $\ell=1,\dots,L$ acting on bit $\ell$ of $z$.
One bit-oracle call is simulated by a weight-oracle call into a fresh register, a CNOT from its bit $\ell$ into $b$, and a second weight-oracle call that clears the register.
Every bit-oracle call is a gate.
\end{proof}

\paragraph{The conjecture.}
The Quantum APSP Conjecture~\cite[Conjecture~1.3]{ambainis2022matching} states that for every $\delta>0$, APSP on $n$-vertex graphs has no quantum algorithm with time $O(n^{5/2-\delta})$.
We write $\mathrm{QAPSP}_c$ for this statement for graphs with integer weights in $[-n^c,n^c]$ and no negative cycle.
Nayebi and Vassilevska Williams showed that an $O(n^{3/2-\varepsilon})$-time quantum algorithm for minimum weight triangle gives APSP in time $\Ot(n^{5/2-\varepsilon/3})$~\cite[Corollary~1]{nayebi2015quantum}, and Ambainis et al.\ state the version for negative triangle~\cite[Theorem~3.8]{ambainis2022matching}.
Their proof sketch does not track the weight range, and subinstances on $m=n^{1/3}$ vertices carry weights up to $n^c=m^{3c}$.
We therefore rebuild the reduction with the weight exponent tracked.
The rebuilt reduction is bookkeeping, and the conjecture is meant for every polynomial weight range.

\begin{proposition}
\label{prop:nt-apsp}
Let $c\ge1$ and $\varepsilon>0$.
If $\mathrm{NT}_{m,3c+6}$ has a bounded-error algorithm with time $O(m^{3/2-\varepsilon})$, then APSP on $n$-vertex graphs with integer weights in $[-n^c,n^c]$ and no negative cycle has a bounded-error algorithm with time $\Ot(n^{5/2-\varepsilon/3})$.
\end{proposition}

\begin{proof}
We follow the grouping of Vassilevska Williams and Williams~\cite{vassilevska2018subcubic} as used by Nayebi and Vassilevska Williams~\cite[Corollary~1]{nayebi2015quantum}, and track the weights.

\emph{All-pairs negative triangle.}
The input is a tripartite graph with parts $A$, $B$, $C$ of size $n$ and weights in $[-n^{c+2},n^{c+2}]$, and the task is to decide for every $(a,b)\in A\times B$ whether some $z\in C$ has $\omega(a,b)+\omega(b,z)+\omega(z,a)<0$.
Let $s=\lceil n^{1/3}\rceil$, cut each part into $g=\lceil n/s\rceil$ groups, and pad every group to exactly $s$ vertices with dummy vertices whose pairs are all non-edges.
Keep an $n\times n$ bit array $D$, initially zero.
For each triple of groups $(A_x,B_y,C_z)$, repeat the following: run the search version of negative triangle on the graph induced by $A_x\cup B_y\cup C_z$, in which every pair $(a,b)$ with $D[a,b]=1$ is a non-edge; if it returns a triangle $(a,b,z)$, verify it with three queries and set $D[a,b]=1$; otherwise go to the next triple.
A recorded pair has a verified negative triangle.
If $(a,b)$ has a witness $z$, then when the loop for the groups of $a$, $b$ and $z$ ends, the search found no negative triangle, so $D[a,b]=1$.
Each call records a new pair or ends a loop, so there are at most $n^2+g^3=O(n^2)$ calls.
Each search makes $O(\log n)$ decision calls by halving the three sides, and each decision call is amplified to error $n^{-4}$ at a factor $O(\log n)$; a union bound over the $O(n^2\log n)$ decision calls bounds the total error by $o(1)$.

\emph{Weights.}
A non-edge, including a deleted or dummy pair, is written as $2n^{c+2}+1$: a triangle that uses it has weight at least $2n^{c+2}+1-2n^{c+2}>0$, and other triangles are unchanged.
Each subinstance has exactly $m=3s\ge3n^{1/3}$ vertices and weights of absolute value at most $2n^{c+2}+1<3^{3c+6}n^{c+2}\le m^{3c+6}$, so it is an instance of $\mathrm{NT}_{m,3c+6}$.

\emph{Oracle.}
One bit-oracle call of a subinstance is simulated by computing the original indices from the local indices and the group numbers, reading $D[a,b]$ into an ancilla with two random access gates, and, controlled on the ancilla, either writing the bit of the code of $2n^{c+2}+1$ or calling the bit oracle of the original graph; dummy indices are treated like deleted pairs.
This costs $O(\log n)$ gates, $O(1)$ random access gates and $O(1)$ oracle calls.
Here random access gates are needed: the subinstances must be read on the fly, since writing each of them out costs $\Theta(n^{2/3})$ gates for each of $\Theta(n^2)$ calls.

\emph{Total.}
The cost is $O(n^2)$ calls of time $\Ot((3s)^{3/2-\varepsilon})$ each, which is $\Ot(n^{5/2-\varepsilon/3})$.

\emph{From APSP to all-pairs negative triangle.}
Ambainis et al.\ reduce the $(\min,+)$ product of two $n\times n$ matrices with entries in $[-R,R]$ to $O(\log(nR))$ calls of all-pairs negative triangle with weights in $[-2R,2R]$, by a simultaneous binary search over the entries~\cite[Theorem~3.6]{ambainis2022matching}, and compute APSP by $O(\log n)$ products~\cite[Theorem~3.2]{ambainis2022matching}; Le Gall and Nishimura study the quantum time of such products directly~\cite{legall2017semiring}.
Replace $\infty$ by $Z=3n^{c+1}$ and cap every product entry at $Z$; then the entries lie in $[-n^{c+1},3n^{c+1}]$, the weights of the all-pairs negative triangle instances lie in $[-6n^{c+1},6n^{c+1}]\subseteq[-n^{c+2},n^{c+2}]$ for $n\ge6$.
The distances are exact: in a graph without negative cycles every walk weighs at least $-(n-1)n^c$, so an entry formed from $j\ge1$ capped values is at least $jZ-(j+1)(n-1)n^c\ge n^{c+1}$, while every true distance is below $n^{c+1}$.
Each step keeps its matrices in quantum memory and passes them on through random access gates.
\end{proof}

\paragraph{The gap.}

\begin{corollary}
\label{cor:nt-gap}
Fix $c\ge1$ and put $c'=3c+6$.
Negative triangle on $m$ vertices with integer weights in $[-m^{c'},m^{c'}]$ can be decided with $O(m^{5/4}\log m)$ bit queries and in time $\Ot(m^{3/2})$, and requires $\Omega(m^{13/12})$ quantum queries.
If the Quantum APSP Conjecture holds for integer weights in $[-n^c,n^c]$, then for every $\varepsilon>0$ there are infinitely many $m$ for which every bounded-error algorithm for this problem needs time at least $m^{3/2-\varepsilon}$; for these $m$ the ratio of time to bit queries is at least $m^{1/4-\varepsilon}/\polylog(m)$.
\end{corollary}

\begin{proof}
The query upper bound is \Cref{thm:threshold} with $t=-1$ and \Cref{lem:oracles}, with $L=O(\log m)$ for fixed $c$.
For the lower bound, give edges weight $-1$ and non-edges weight $3$: three edges weigh $-3$, and every other triangle weighs at least $1$, so \Cref{cor:mwt-lower}, with the embedding of \Cref{prop:embed}, applies.
Grover search over the $\binom m3$ triples, with $3L$ bit queries and an adder of $O(L)$ gates per triple, takes time $\Ot(m^{3/2})$.
If $\mathrm{QAPSP}_c$ holds, \Cref{prop:nt-apsp} shows that the time is not $O(m^{3/2-\varepsilon})$, whatever $\varepsilon>0$; so for every $\varepsilon$ there are infinitely many $m$ with time above $m^{3/2-\varepsilon}$, while the bit-query bound holds for every $m$.
\end{proof}

The same holds for directed graphs: the query bound is \Cref{cor:mwt}(c), and an undirected instance is a directed one with both orientations, so the time bound transfers.
As usual in fine-grained complexity, statements of the form ``time $m^{3/2-o(1)}$'' hold only in this infinitely-often sense.
With \Cref{cor:mwt}, the comparison that Nayebi and Vassilevska Williams set up when they noted that no query lower bound for \MWT{} was known~\cite[p.~11]{nayebi2015quantum} becomes a polynomial gap.
The gap extends to the problems that reduce to and from negative triangle.

\begin{proposition}
\label{prop:nt-family}
With integer weights of absolute value at most $W\ge2$, problem~(i) and its directed version have bit-query complexity $O(m^{5/4}\log^2W)$ and the other problems $O(m^{5/4}\log W)$; under $\mathrm{QAPSP}_c$ with weights $m^{O(c)}$, each problem needs time $m^{3/2-o(1)}$ in the sense of \Cref{cor:nt-gap}:
(i) \MWT{}, with a witness, and maximum weight triangle;
(ii) ``some triangle has weight at most $t$'' for a given $t$;
(iii) metricity: for a symmetric integer matrix $d$ with positive off-diagonal entries and zero diagonal, decide whether $d(x,z)\le d(x,y)+d(y,z)$ for all $x,y,z$;
(iv) for $n\times n$ matrices $A$, $B$, $C$, decide whether $C_{ij}\le\min_k(A_{ik}+B_{kj})$ for all $i,j$;
(v) the directed versions of (i) and (ii).
\end{proposition}

\begin{proof}
A weight query costs $L=O(\log W)$ bit queries by \Cref{lem:oracles}.
For (i), adding $W+1$ to every weight moves the weights into $[2W+1]$ and every triangle weight by $3(W+1)$, so \Cref{cor:mwt}(a) gives $O(m^{5/4}\log W)$ weight queries and $O(m^{5/4}\log^2W)$ bit queries; maximum weight triangle is \MWT{} of $-\omega$.
For (ii), and for (iii) and (iv) through the maps below, \Cref{thm:threshold} gives $O(m^{5/4})$ weight queries; (v) is the same with \Cref{cor:mwt}(c).
For (iii), let $H$ be the graph on $V\times\{1,2,3\}$ with weights $d(x,y)$ between $(x,1)$ and $(y,2)$, $d(y,z)$ between $(y,2)$ and $(z,3)$, $-d(x,z)$ between $(z,3)$ and $(x,1)$, and $\infty$ inside each part; a negative triangle of $H$ is exactly a violation, and degenerate triples do not count, since $x=y$ or $y=z$ gives sum $0$ and $x=z$ gives $2d(x,y)>0$.
For (iv), the tripartite graph with weights $A_{ik}$, $B_{kj}$ and $-C_{ij}$ has a negative triangle exactly when some $C_{ij}>A_{ik}+B_{kj}$; non-edges are first replaced by finite values as in \Cref{prop:nt-apsp}.
For the time bounds, negative triangle reduces to each problem with $O(1)$ queries and $O(\log m)$ gates per simulated query, and \Cref{prop:nt-apsp} applies.
For (i) and (ii), negative triangle is ``$\MWT\le-1$''; for (iv), the map above is a bijection between tripartite instances.
For (iii), given a tripartite instance with weights in $[-W,W]$, put $\Lambda=3W+1$, $d=\Lambda+\omega$ on pairs between $A$ and $B$ and between $B$ and $C$, $d(a,z)=2\Lambda-\omega(z,a)$ for $a\in A$ and $z\in C$, $d=\Lambda$ between distinct vertices of one part, and $0$ on the diagonal.
All off-diagonal entries lie in $[\Lambda-W,2\Lambda+W]$.
A violation $d(x,z)>d(x,y)+d(y,z)$ needs $d(x,z)>2(\Lambda-W)=4W+2$, and only pairs between $A$ and $C$ exceed $\Lambda+W=4W+1$, so $\{x,z\}=\{a,z\}$ with $a\in A$ and $z\in C$.
If $y\in B$ the violation says exactly that $\omega(a,y)+\omega(y,z)+\omega(z,a)<0$; if $y$ lies in $A$ or $C$, the right side is at least $\Lambda+(2\Lambda-W)>2\Lambda+W$, so there is no violation.
\end{proof}

These reductions are those of Vassilevska Williams and Williams~\cite{vassilevska2018subcubic}.
For zero-weight triangle the analogous gap is known: Buhrman, Loff, Patro and Speelman compare its query bound with its conditional time bound~\cite[Section~5]{buhrman2021limits}.

\section{Triangles against cycles}
\label{sec:separation}

In this section a graph has weights in $[M]\cup\{\infty\}$, a cycle of an undirected graph has at least three vertices, and \MWC{} asks for the least weight of a cycle, which is $\infty$ for a forest.

\subsection{The separation}

\begin{theorem}
\label{thm:separation}
Let $M\ge1$ and consider graphs on $n$ vertices with weights in $[M]\cup\{\infty\}$.
For every integer $t$, deciding whether some triangle has weight at most $t$ costs $O(n^{5/4})$ quantum queries, with a constant independent of $M$ and $t$, while deciding whether some cycle has weight at most $n$ requires $\Omega(n^{3/2})$ quantum queries.
Computing the minimum weight of a triangle costs $O(n^{5/4}\log M)$ quantum queries, while computing the minimum weight of a cycle requires $\Omega(n^{3/2})$.
\end{theorem}

\begin{proof}
For the threshold version, \Cref{thm:threshold} gives $O(n^{5/4})$ queries for every $M$ and every $t$, and for the value, \Cref{cor:mwt} gives $O(n^{5/4}\log M)$.
On the hard inputs of \Cref{lem:ck-forest} every pair has weight $1$ or $\infty$; a forest has no cycle, and a graph with a cycle on at most $n$ vertices has a cycle of weight at most $n$.
Hence deciding whether some cycle has weight at most $n$ decides whether the graph is a forest, and so does computing the minimum weight of a cycle; both need $\Omega(n^{3/2})$ queries by \Cref{lem:ck-forest}.
\end{proof}

The gap $n^{3/2}/(n^{5/4}\log M)=n^{1/4}/\log M$ is polynomial when $\log M\le n^{1/4-\varepsilon}$ for a constant $\varepsilon>0$.
At $M=1$ it is the dichotomy of Childs and Kothari between finitely many forbidden subgraphs and cycles~\cite{childs2012minor}, and the gap between triangle detection, $O(n^{5/4})$~\cite{legall2014triangle,carette2020extended}, and cycle detection, $\Theta(n^{3/2})$~\cite{childs2012minor}.
With weights the gap stays $n^{1/4}$ up to the factor $\log M$.
Corollary~2 of \RVW{}~\cite{roditty2011minimum} is not contradicted: its additive term $n^2\log n\log nM$ already pays for reading the input.
The next subsection shows that the stronger analogue, with an additive overhead of $n^{3/2-\Omega(1)}$ queries, fails for a natural class of reductions.

\subsection{A no-go theorem for reductions}

The separation alone does not say that the reduction of \RVW{} has no cheap query version, because a reduction could make many queries of its own.
We state the question for the girth, the length of a shortest cycle, which is \MWC{} with unit weights: the lower bound of \Cref{lem:ck-forest} is for unweighted graphs, and a reduction for \MWC{} with weights in $[M]$ is in particular one for the girth.

\begin{definition}
\label{def:girth-reduction}
A \emph{girth algorithm with a triangle oracle} computes the girth of every unweighted undirected $n$-vertex graph $G$ with error at most $1/3$.
It makes $Q_0$ queries to $G$ and $K$ calls, possibly coherent, to an oracle that returns the minimum weight of a triangle of a graph $H$ on $n'$ vertices with weights in $[M']\cup\{\infty\}$, and it answers each weight query of an oracle graph exactly with at most $q$ queries to $G$, possibly using classical data computed earlier.
\end{definition}

The reduction of \RVW{}~\cite[Theorem~1]{roditty2011minimum} makes one call, on $n'=O(n)$ vertices with $M'=O(M)$, so it is of this kind with $K=1$.

\begin{theorem}
\label{thm:nogo}
There are absolute constants $c_0,C_0>0$ such that every girth algorithm with a triangle oracle satisfies
\[
Q_0+C_0\,qK\log(K+2)\,n'^{5/4}\log M'\ge c_0\,n^{3/2}.
\]
In particular, if $Q_0<c_0n^{3/2}/2$, $K=O(\log n)$, $n'=O(n)$ and $\log M'=n^{o(1)}$, then $q\ge n^{1/4-o(1)}$.
For oracles that decide ``the minimum weight of a triangle is at most $\tau$'' the factor $\log M'$ disappears, and so does the condition on $M'$.
\end{theorem}

\begin{proof}
Let $A$ be a girth algorithm with a triangle oracle; we build an algorithm $B$ that computes the girth with direct queries to $G$ only.

\emph{Simulating one call.}
Let $S$ be the algorithm of \Cref{cor:mwt}(a) for the minimum weight of a triangle on $n'$ vertices, which makes $O(n'^{5/4}\log M')$ queries to the oracle graph and outputs the correct value with probability at least $5/6$; we run it as a unitary circuit, deferring its measurements.
We repeat $S$ $O(\log(K+2))$ times and take the majority value, which is correct with probability at least $1-\delta$ for $\delta=1/(10^4K^2)$.
We answer each query of $S$ to the oracle graph by computing the weight into a clean register with the $q$-query subroutine, using it, and uncomputing it, at $2q$ queries per simulated query.
We then copy the majority value into the output register of the call and run the whole procedure in reverse to restore the workspace.
By the standard argument for this compute, copy and uncompute pattern~\cite[Section~1]{hoyer2003search}, the resulting operation differs from the ideal oracle by $O(\sqrt{\delta})$ on every input state.
This also covers coherent calls, whose graph is given in superposition.

\emph{Error and cost.}
By the hybrid argument~\cite{bennett1997strengths}, replacing $K$ ideal calls by these operations moves the final state of $A$ by $O(K\sqrt{\delta})\le0.03$.
Hence $B$ outputs the girth with probability at least $2/3-0.06>1/2$, and a constant number of repetitions with a plurality vote reduce the error to $1/3$.
Each repetition of $B$ makes $Q_0+O(qK\log(K+2)\,n'^{5/4}\log M')$ queries.

\emph{Conclusion.}
The algorithm $B$ computes the girth, so it decides whether $G$ is a forest, and \Cref{lem:ck-forest} gives the displayed inequality for suitable absolute constants $c_0$ and $C_0$.
Suppose $Q_0<c_0n^{3/2}/2$, $K=O(\log n)$ and $n'=O(n)$.
Then the inequality gives $q\ge n^{1/4}/(O(\log n\log\log n)\cdot\log M')$, which is $n^{1/4-o(1)}$ when $\log M'=n^{o(1)}$.
For an oracle that decides ``the minimum weight of a triangle is at most $\tau$'', we simulate it with the decision algorithm of \Cref{thm:threshold}, whose cost $O(n'^{5/4})$ does not depend on the weights, and the same argument gives $q=\Omega(n^{1/4}/(\log n\log\log n))$ without any condition on $M'$.
\end{proof}

In the reduction of \RVW{}~\cite[Theorem~1]{roditty2011minimum} the triangle weights encode distances in $G$, and a single entry such as ``$d(x,z)\le2$'' is the OR of up to $n-2$ input bits, which costs $\Omega(\sqrt n)$ quantum queries~\cite{bennett1997strengths}.
By \Cref{thm:nogo} this cost is not a feature of their construction: every reduction of this kind with $O(\log n)$ calls on $O(n)$ vertices and $\log M'=n^{o(1)}$ has $q\ge n^{1/4-o(1)}$, or makes $\Omega(n^{3/2})$ queries outside its oracle calls.
The proof is a standard composition argument, and the content of the theorem is the model in which it applies.

\section{Conclusion and open problems}
\label{sec:open}

We showed that every threshold triangle predicate costs $O(n^{5/4})$ quantum queries, whatever the weights, so that \MWT{} costs $O(n^{5/4}\log M)$ and negative triangle $O(n^{5/4})$; with the bound of Cornelissen, Gilani and Zhou, weighted and unweighted triangle problems have the same known bounds up to the factor $\log M$.
The construction applies to every triangle predicate at a cost $w^{1/4}$ in its width, so exact sums over $[M]$ cost $O(n^{5/4}M^{1/4})$ for $M\le n^{1/3}$, and over large alphabets some exact sums cost $n^{9/7-o(1)}$ queries.
In quantum queries \MWT{} is polynomially easier than \MWC{}, although classically their running times are equivalent.
Several questions remain.

\paragraph{The factor $\log M$.}
Is it necessary for \MWT{}?
The threshold version has no such factor, and the binary search of \Cref{cor:mwt} is the only place where it enters.

\paragraph{Reductions.}
Is there a reduction from \MWT{} to unweighted triangle detection with overhead $\polylog(nM)$, which would make every future triangle algorithm an algorithm for \MWT{}?
\Cref{thm:blackbox} and \Cref{prop:blackbox-ext} rule out $1$-local OR reductions, also adaptive ones with one-sided acceptance, and a reduction that makes many queries of its own could only be ruled out by a new lower bound for $f_t$.
Without a reduction, progress on unweighted detection would transfer to \MWT{} when the new algorithm uses the input only through a kept-set rule in the sense of \Cref{def:rule}.

\paragraph{Exact sums at intermediate alphabets.}
For exact sums with weights in $[M]$, the cost lies between $\Omega(n^{13/12})$ and $O(\min\{n^{5/4}M^{1/4},n^{9/7}\})$ for $M<2\binom n3$, and for larger alphabets some exact sum costs $n^{9/7\pm o(1)}$ by the bound of Belovs and Rosmanis.
No known lower bound separates exact sums from unweighted detection at any $M\le n^{1/3}$, and \Cref{lem:width-codegree} is tight for the rule we use, so a better upper bound needs another kept set or another algorithm.
Where between these regimes does the cost of exact sums start to grow, and is the transition at a polynomial alphabet size?
The question is how the query complexity changes as the set of weights grows from the two values of a subgraph problem; for thresholds the known bounds do not change, up to the factor $\log M$.

\paragraph{Lower bounds.}
\Cref{prop:embed} transfers every lower bound for unweighted triangle detection to \MWT{} with weights in $\{1,2\}$, so a better lower bound for triangle detection would at once improve the one for \MWT{}.
By \Cref{thm:threshold}, no lower bound above $n^{5/4}$ can hold for a threshold predicate, so for thresholds the weights leave no more room than unweighted detection does.

\paragraph{Time.}
Under the Quantum APSP Conjecture, negative triangle has a polynomial gap between quantum queries and time (\Cref{cor:nt-gap}).
The conjecture concerns polynomial weights, and the reduction of \Cref{prop:nt-apsp} produces weights $m^{3c+6}$.
Does a gap between queries and time persist for weights $n^{o(1)}$, where the conjecture says nothing?

\section*{Code availability}
\addcontentsline{toc}{section}{Code availability}
\label{sec:code}

No proof in this paper depends on a computer.
The program \texttt{barrier\_checks.py}, published with this paper as an ancillary file in the folder \texttt{anc/} of the source archive, checks small cases of \Cref{prop:embed}, \Cref{lem:fooling}, \Cref{thm:blackbox} (the count $\binom{M+1}2$ for a single triangle, proved after the theorem, by integer programming for $M\le8$), \Cref{prop:crt}, \Cref{cor:blackbox-cost} and the remark on order types after \Cref{prop:blackbox-ext}.
It runs with \texttt{python3 barrier\_checks.py} (Python~3 with numpy and scipy, about five seconds).
The file \texttt{anc/README.md} explains each line of its output, and \texttt{anc/barrier\_checks.out} is the output of our run.

\section*{Use of AI tools}
\addcontentsline{toc}{section}{Use of AI tools}

Large-language-model agents (Anthropic's Claude models, run as agents with code execution and web access) were used throughout this work, under the author's direction.
Agents only searched the literature and checked citations against the cited papers and also ran the computer tests.
The computer tests are the checks of the ancillary program.
The author takes full responsibility for every claim and every proof in it; no AI system is an author of this paper.

\section*{Acknowledgements}
\addcontentsline{toc}{section}{Acknowledgements}

The author thanks Prof.\ Rajendra Kumar (IIT Delhi) for posing the problem of the quantum complexity of minimum weight cycle and triangle.

\bibliographystyle{quantum}
\bibliography{references}

\appendix
\section{The learning graph in full}
\label{app:lg}

This appendix proves \Cref{prop:kept-rule}, and with it \Cref{thm:threshold} and \Cref{thm:width}, without the internals of the paper of Carette, Lauri\`ere and Magniez~\cite{carette2020extended}.
Their analysis is written for Boolean inputs, and we need it over every finite alphabet with a constant that does not depend on the alphabet.
We therefore state the two composition rules we use, their Lemma~4.1 (OR) and their Theorem~4.2 (Johnson composition, with their Lemmas~3.6 and~3.7 built in), for adaptive learning graphs over a finite alphabet, and prove them.
The proofs add weights and squared flows, and they see an input value only through the rule that a weight may depend on the values already loaded; this is why nothing depends on $\Sigma$.
\Cref{sec:app-clm} records two points where the application in~\cite{carette2020extended} needs the hypotheses used here, \Cref{sec:app-graph} builds the learning graph and computes its complexity stage by stage, and \Cref{sec:app-width} proves the bound for predicates of bounded width.

\subsection{Learning graphs that start from loaded positions}
\label{sec:app-rel}

Let $f\colon\Sigma^D\to\{0,1\}$.
Inside a composition, a learning graph starts after some positions have been loaded, and it may use their values.
For a set $P\subseteq[D]$ and an assignment $\lambda\in\Sigma^P$, write $Z_\lambda=\{\omega\in\Sigma^D:\omega_P=\lambda\}$.

\begin{definition}[Learning graph relative to $\lambda$]
\label{def:relative}
A \emph{learning graph for $f$ relative to $\lambda$} is a directed acyclic multigraph with a root labelled $P$, in which every vertex $v$ carries a label $S(v)\supseteq P$.
Every arc $e$ goes from a vertex labelled $S$ either to a vertex labelled $S\cup\{j\}$ with $j\notin S$, in which case it \emph{loads} $j$ and carries a weight $w_e(\omega_S)\ge0$ that depends on $\omega$ only through $\omega_S$, or to a vertex labelled $S$, in which case it is \emph{empty} and carries no weight.
For every $\omega\in Z_\lambda$ with $f(\omega)=1$ there is a unit flow $p_\omega$ from the root that vanishes on every loading arc with $w_e(\omega_S)=0$ and whose sinks have labels $S$ such that $f(\omega')=1$ for every $\omega'$ with $\omega'_S=\omega_S$.
For $\omega\in Z_\lambda$ put $C^0(G,\omega)=\sum_ew_e(\omega_S)$ if $f(\omega)=0$ and $C^1(G,\omega)=\sum_ep_\omega(e)^2/w_e(\omega_S)$ if $f(\omega)=1$, both sums over loading arcs, the second over arcs with $p_\omega(e)>0$.
Let $C^0(G)$ and $C^1(G)$ be the maxima of these over $\omega\in Z_\lambda$, with $\max\emptyset=0$.
\end{definition}

With $P=\emptyset$ and no empty arcs this is \Cref{def:learning-graph}.
Multiplying every weight by $\theta>0$ multiplies $C^0$ by $\theta$ and $C^1$ by $1/\theta$, so only the product $C^0(G)C^1(G)$ matters, and its square root is the complexity.
Empty arcs make compositions easier to describe, and they can be removed at the end.

\begin{lemma}[Contraction]
\label{lem:contract}
A learning graph for $f$ relative to the empty assignment, possibly with empty arcs, can be turned into an adaptive learning graph for $f$ in the sense of \Cref{def:learning-graph} with the same values $C^0(G,\omega)$ and $C^1(G,\omega)$ for every input $\omega$.
\end{lemma}

\begin{proof}
Merge the two ends of every empty arc, that is, replace each class of the equivalence relation generated by the empty arcs by one vertex, and delete the empty arcs.
The vertices of a class have the same label.
Every remaining arc loads a position, so labels strictly grow along every directed path of the merged graph, and the merged graph is acyclic.
Weights and the flow on loading arcs are kept.
Conservation of a flow at a merged vertex is the sum of conservation at its members, in which the flow on the empty arcs inside the class cancels.
A merged vertex with net inflow contains a sink of the original flow, and all its members have the same label, so its label still certifies $f$.
Both complexities are sums over loading arcs and do not change.
\end{proof}

\begin{lemma}[OR composition; {\cite[Lemma~4.1]{carette2020extended}} over a finite alphabet]
\label{lem:or}
Let $f=f_1\vee\dots\vee f_m$ with $f_i\colon\Sigma^D\to\{0,1\}$, let $\lambda\in\Sigma^P$, and let $G_i$ be a learning graph for $f_i$ relative to $\lambda$.
Suppose that every $\omega\in Z_\lambda$ with $f(\omega)=1$ has $f_i(\omega)=1$ for at least $k\ge1$ indices $i$.
Then there is a learning graph $G$ for $f$ relative to $\lambda$ with $C^1(G)\le1$ and, for every $\omega\in Z_\lambda$ with $f(\omega)=0$,
\[
C^0(G,\omega)\le\frac1k\sum_{i=1}^mC^0(G_i,\omega)\,C^1(G_i).
\]
If the weights of each $G_i$ depend only on loaded values, so do those of $G$.
\end{lemma}

\begin{proof}
Identify the roots of $G_1,\dots,G_m$, which all carry the label $P$, and multiply every weight of $G_i$ by $\theta_i=C^1(G_i)/k$.
The factor $\theta_i$ is a maximum over $Z_\lambda$, so it depends on $\lambda$ only.
A negative input of $f$ is negative for every $f_i$, and $C^0(G,\omega)=\sum_i\theta_iC^0(G_i,\omega)$ is the bound.
For a positive $\omega$, choose $k$ indices with $f_i(\omega)=1$, send flow $1/k$ into each of these components, and route it there along $p^{G_i}_\omega$.
If $\theta_i=0$ then $C^1(G_i,\omega)=0$, so this flow uses no loading arc of $G_i$; otherwise the rescaling keeps zero weights zero; either way the flow vanishes on loading arcs of weight~$0$.
Then $C^1(G,\omega)=\sum_ik^{-2}C^1(G_i,\omega)/\theta_i\le k\cdot k^{-2}\cdot k=1$, where the sum is over the chosen $i$ with $\theta_i>0$, and every sink is a sink of some $p^{G_i}_\omega$, whose label certifies $f_i\le f$.
\end{proof}

The second rule is a learning-graph form of a walk on the Johnson graph: first load the positions that belong to a set $A_0$ of $k-r$ elements, then add $r$ elements one at a time, and at a $k$-set $A$ run a learning graph that may use everything loaded for $A$.
For the flow, the useful sets are those that contain a fixed $r$-set $T$.

\begin{lemma}[Johnson composition; {\cite[Theorem~4.2]{carette2020extended}} over a finite alphabet]
\label{lem:johnson}
Let $U$ be a set of $N$ elements and let $1\le r<k$ be integers with $2k\le N$.
Let $J$ map subsets of $U$ to subsets of $[D]$ with $J(A')\subseteq J(A'')$ for $A'\subseteq A''$, and let $s,u\ge0$ be such that $|J(A_0)|\le s$ for every $(k-r)$-subset $A_0$ and $|J(A'\cup\{j\})\setminus J(A')|\le u$ whenever $k-r\le|A'|<k$ and $j\in U\setminus A'$.
Let $f=\bigvee_Af_A$ over the $k$-subsets $A$ of $U$, and let $\lambda\in\Sigma^P$.
Assume:
\begin{enumerate}[label=(J),leftmargin=*,itemsep=0pt]
\item every $\omega\in Z_\lambda$ with $f(\omega)=1$ has an $r$-subset $T\subseteq U$ such that $f_A(\omega)=1$ for every $k$-subset $A\supseteq T$.
\end{enumerate}
For every $k$-subset $A$ and every assignment $\mu$ of $P\cup J(A)$ that extends $\lambda$, let $G_{A,\mu}$ be a learning graph for $f_A$ relative to $\mu$.
Then there is a learning graph $G$ for $f$ relative to $\lambda$ with $C^1(G)\le r+2$ and, for every $\omega\in Z_\lambda$ with $f(\omega)=0$,
\[
C^0(G,\omega)\le 2^rs^2+r\,2^rN\Bigl(\frac N{k-r+1}\Bigr)^{r-1}u^2+\Bigl(\frac N{k-r+1}\Bigr)^r\,\mathop{\mathbb{E}}_A\Bigl[C^0(G_{A,\mu},\omega)\,C^1(G_{A,\mu})\Bigr],
\]
where $A$ is a uniform $k$-subset of $U$ and $\mu=\omega_{P\cup J(A)}$.
If the weights of each $G_{A,\mu}$ depend only on loaded values, so do those of $G$.
\end{lemma}

\begin{proof}
\emph{Construction.}
Let $m_0=\binom{N-r}{k-r}$.
For every set $A'\subseteq U$ with $k-r\le|A'|\le k$ there is a vertex $v(A')$ with label $P\cup J(A')$.
To \emph{load $J(A'')$ from $v(A')$} means to follow a path of new vertices that loads the positions of $J(A'')\setminus(P\cup J(A'))$ one at a time, in a fixed order, and ends at $v(A'')$; if there are no such positions, the path is one empty arc.
Stage~$0$ loads $J(A_0)$ from the root for every $(k-r)$-subset $A_0$, with weight $\sigma_0=s/m_0$ on each arc.
Stage~$\ell$, for $1\le\ell\le r$, loads $J(A'\cup\{j\})$ from $v(A')$ for every $A'$ of size $k-r+\ell-1$ and every $j\in U\setminus A'$, with weight $\sigma_\ell=u/m_0$ on each arc.
Since $J$ is monotone, the label of $v(A'')$ is the same along every path into it.
Stage~$r+1$ attaches at each $v(A)$ with $|A|=k$ a copy of $G_{A,\mu}$ for each value of $\mu$, with its root identified with $v(A)$ and all its weights multiplied by $\tau_A=C^1(G_{A,\mu})/m_0$; an arc of the copy for $\mu$ gets weight $0$ on inputs with $\omega_{P\cup J(A)}\ne\mu$.
The weights $\sigma_\ell$ are constants, and $\tau_A$ and the choice of the active copy depend on the label of $v(A)$, so all weights depend on loaded values only.

\emph{Flow.}
Let $\omega\in Z_\lambda$ be positive and let $T=\{j_1,\dots,j_r\}$ be as in~(J).
Send flow $1/m_0$ along the Stage~$0$ path of every $(k-r)$-set $A_0$ disjoint from $T$; there are $m_0$ of them.
At Stage~$\ell$, the vertex $v(A_0\cup\{j_1,\dots,j_{\ell-1}\})$ passes its flow $1/m_0$ on to $v(A_0\cup\{j_1,\dots,j_\ell\})$; distinct sets $A_0$ give distinct vertices, since $A_0$ is disjoint from $T$.
The sets $A_0\cup T$ are exactly the $k$-sets that contain $T$, each reached once with flow $1/m_0$.
Each of them has $f_A(\omega)=1$ by~(J), so $G_{A,\mu}$ has a flow for $\omega$, and we route the flow $1/m_0$ along it.
Its sinks certify $f_A$, hence $f$.

\emph{Positive complexity.}
At Stage~$0$ the flow uses $m_0$ paths of at most $s$ arcs, each carrying $1/m_0$, so its contribution is at most $m_0\cdot s\cdot m_0^{-2}/\sigma_0=1$; the same computation with $u$ gives at most $1$ at each Stage~$\ell\le r$.
At Stage~$r+1$ the contribution is $\sum_{A\supseteq T}m_0^{-2}C^1(G_{A,\mu},\omega)/\tau_A\le m_0\cdot m_0^{-2}\cdot m_0=1$.
Hence $C^1(G)\le r+2$.

\emph{Negative complexity.}
Let $\omega$ be negative.
Stage~$0$ has $\binom N{k-r}$ paths of at most $s$ arcs, so it contributes at most $\binom N{k-r}s^2/m_0$.
Stage~$\ell$ has $\binom N{k-r+\ell-1}(N-k+r-\ell+1)\le\binom N{k-r+\ell-1}N$ paths of at most $u$ arcs and contributes at most $\binom N{k-r+\ell-1}Nu^2/m_0$.
Stage~$r+1$ contributes $\sum_A\tau_AC^0(G_{A,\mu},\omega)=\binom Nk m_0^{-1}\,\mathbb{E}_A[C^0(G_{A,\mu},\omega)C^1(G_{A,\mu})]$.
It remains to bound three ratios of binomial coefficients.
First, $\binom N{k-r}/\binom{N-r}{k-r}=\prod_{i=0}^{r-1}\frac{N-i}{N-k+r-i}\le2^r$, since $N-i\le2(N-k+r-i)$ follows from $2k\le N$ and $i\le r-1$.
Second, $\binom N{k-r+\ell-1}/\binom N{k-r}=\prod_{i=0}^{\ell-2}\frac{N-k+r-i}{k-r+i+1}\le(\frac N{k-r+1})^{\ell-1}$.
Third, $\binom Nk/\binom{N-r}{k-r}=\prod_{i=0}^{r-1}\frac{N-i}{k-i}\le(\frac N{k-r+1})^r$.
Summing the stages, and bounding each Stage~$\ell$ by Stage~$r$ since $N\ge k-r+1$, gives the claim.
\end{proof}

\Cref{lem:or,lem:johnson} are the statements of Carette, Lauri\`ere and Magniez with their speciality lemma (Lemma~3.6) and their loading procedure (Lemma~3.7, a path whose arcs all have the same weight) written into the proofs; our weights $\sigma_\ell$ are their rescaling.
The differences are the alphabet, the relative form of \Cref{def:relative}, which makes explicit what their notation $G_{A,x_{I(A)}}$ means, and hypothesis~(J), which the next subsection explains.

\subsection{Two remarks on the unweighted application}
\label{sec:app-clm}

Carette, Lauri\`ere and Magniez state Theorem~4.2 under the hypothesis that every positive input $y$ has an $r$-set $T_y$ whose image $I(T_y)$ is a $1$-certificate for $y$, and they decompose triangle detection as $\bigvee_X(h_X\vee f_X)$, where $f_X$ says that some triangle has no vertex in $X$~\cite[Section~5.1]{carette2020extended}.
The next lemma shows that their construction uses slightly different hypotheses.
Neither point affects their bound: the learning graph they build is the one of \Cref{sec:app-graph} for weights in $\{1,\infty\}$, and the proof there uses~(J) and the function $g_X$.

\begin{lemma}
\label{lem:clm-remarks}
Consider unweighted graphs on $V$, a set $X\subseteq V$, and the set $\Delta(X)$ of pairs $\{u,v\}\subseteq V\setminus X$ that have no common neighbour in $X$.
\begin{enumerate}[label=(\alph*),leftmargin=*,itemsep=0pt]
\item For every graph $y$ and every pair $\{u,v\}\subseteq V\setminus X$, the set $I_X(\{u,v\})$ of pairs between $X$ and $\{u,v\}$ is not a $1$-certificate of triangle detection for $y$.
\item Let $K_4$ have vertices $x,u,v,z$ and let $X=\{x\}$. Then $f_X(K_4)=1$, but no pair of $\Delta(X)$ lies in a triangle of $K_4$.
\end{enumerate}
\end{lemma}

\begin{proof}
(a) The graph that agrees with $y$ on $I_X(\{u,v\})$ and has no other edge has all its edges between the disjoint sets $X$ and $\{u,v\}$, so it is bipartite and has no triangle.
(b) The triangle $\{u,v,z\}$ has no vertex in $X$, so $f_X(K_4)=1$.
Each of its three pairs has the common neighbour $x\in X$, so $\Delta(X)$ contains none of them, and the pairs of $K_4$ that contain $x$ are not pairs of $V\setminus X$.
\end{proof}

Part~(a) says that the hypothesis of their Theorem~4.2 fails in their application, for every input.
Their proof does not use it: it sends the flow into $G_{A,y_{I(A)}}$ for every $A\supseteq T_y$, which needs $f_A(y)=1$ for all these $A$, that is, hypothesis~(J), and in their application (J) holds by heredity, as in Stages~3 and~5 below.
Part~(b) says that their component $F_X$, whose flows end at a pair of $\Delta(X)$, has no flow for the positive input $K_4$ of $f_X$, so it is not a learning graph for $f_X$ as their Lemma~4.1 requires.
It is a learning graph for the function $g_X$ of \Cref{sec:app-graph} with weights in $\{1,\infty\}$ and $t=3$, and $h_X\vee g_X$ is still triangle detection.

\subsection{The learning graph for a kept-set rule}
\label{sec:app-graph}

Fix a predicate $P$ and a kept-set rule $\Delta$ as in \Cref{def:rule}, and integers $|X|$, $|A|$, $|B|$ with $1\le|X|\le n$, $2\le|B|$, $2|B|\le|A|$ and $2|A|\le n$.
For a set $X$ of size $|X|$ let
\begin{align*}
h_X(\omega)=1&\iff\text{some witness has a vertex in }X,\\
g_X(\omega)=1&\iff\text{some }z\in V\text{ and }\{u,v\}\in\Delta(X,V,z)\text{ have }P\bigl(\omega(u,v);\beta_z(u,v)\bigr).
\end{align*}
Then $F_P=h_X\vee g_X$ for every $X$.
Indeed, a pair $\{u,v\}\in\Delta(X,V,z)$ has $z\notin\{u,v\}$ by~(R1), so $g_X\le F_P$; and if $F_P(\omega)=1$ and $h_X(\omega)=0$, every witness avoids $X$ and is kept by~(R2), so $g_X(\omega)=1$.
Let $g_{X,A}$ be defined as $g_X$ with $\Delta(X,A,z)$ in place of $\Delta(X,V,z)$, and $g_{X,A,z}$ and $g_{X,B,z}$ as $g_{X,A}$ and $g_{X,B}$ with the apex fixed to $z$.
Let $J_X(A)$ be the set of pairs $\{x,a\}$ with $x\in X$ and $a\in A\setminus X$, and $J_z(B)$ the set of pairs $\{z,b\}$ with $b\in B\setminus(X\cup\{z\})$.

\begin{lemma}
\label{lem:lg-bound}
With this notation, $F_P$ has an adaptive learning graph of complexity
\[
O\Bigl(\Bigl(|X|n^2+|X|^2|A|^2+\frac{n^2|X|^2}{|A|}+\frac{n^3|B|^2}{|A|^2}+\frac{n^3}{|B|}+\frac{n^3}{|B|^2}\,\mathbb{E}\,|\Delta(X,B,z)|\Bigr)^{1/2}\Bigr)
\]
with an absolute constant, where $X$ is a uniform $|X|$-subset of $V$, $B$ a uniform $|B|$-subset of $V$ and $z$ a uniform vertex, all independent.
\end{lemma}

\begin{proof}
The learning graph has six stages, listed in \Cref{tab:stages}.
We build it from the inside out, and $\omega$ denotes a negative input of the function at hand.

\emph{Stage 6, one apex and one set $B$.}
Fix $X$, $z$, $B\subseteq A$ and the values $\mu$ of the positions $J_X(A)\cup J_z(B)$.
These values determine $\Delta(X,B,z)$ by~(R1): its pairs lie in $B\setminus X\subseteq A\setminus X$, so the weights between $X$ and the pair are in $J_X(A)$, and the two apex weights are in $J_z(B)$ when $z\notin X$ and in $J_X(A)$ when $z\in X$.
For each $\{u,v\}\in\Delta(X,B,z)$ take one arc of weight $1$ that loads $\{u,v\}$; this position is new, since $u,v\notin X$ and $z\notin\{u,v\}$.
The label at its end fixes $\beta_z(u,v)$ and $\omega(u,v)$, so this single arc is a learning graph, with $C^0=C^1=1$, for the event that $P(\omega(u,v);\beta_z(u,v))$ holds.
\Cref{lem:or} with $k=1$ gives a learning graph $G_{X,B,z}$ for $g_{X,B,z}$ relative to $\mu$ with $C^0\le|\Delta(X,B,z)|$ and $C^1\le1$.

\emph{Stage 5, one apex.}
Apply \Cref{lem:johnson} on $U=A$, with $k=|B|$, $r=2$, $J=J_z$, $s=|B|$ and $u=1$, to the graphs $G_{X,B,z}$.
Hypothesis~(J) holds: if $g_{X,A,z}(\omega)=1$ through $\{u,v\}\in\Delta(X,A,z)$, then $\{u,v\}\in\Delta(X,B,z)$ for every $B\supseteq\{u,v\}$ by heredity~(R1), so $g_{X,B,z}(\omega)=1$.
This gives $G_{X,A,z}$ for $g_{X,A,z}$ relative to the values on $J_X(A)$, with $C^1\le4$ and, using $|A|/(|B|-1)\le2|A|/|B|$,
\[
C^0(G_{X,A,z},\omega)\le4|B|^2+16\frac{|A|^2}{|B|}+4\frac{|A|^2}{|B|^2}\,\mathbb{E}_B|\Delta(X,B,z)|.
\]

\emph{Stage 4, the apex.}
\Cref{lem:or} over $z\in V$ with $k=1$ gives $G_{X,A}$ for $g_{X,A}=\bigvee_zg_{X,A,z}$ with $C^1\le1$ and $C^0(G_{X,A},\omega)\le4\sum_zC^0(G_{X,A,z},\omega)$.

\emph{Stage 3, the set $A$.}
Apply \Cref{lem:johnson} on $U=V$, with $k=|A|$, $r=2$, $J=J_X$, $s=|X||A|$ and $u=|X|$; adding an element $j\notin X$ to a set adds the $|X|$ pairs between $X$ and $j$, and adding $j\in X$ adds nothing.
Hypothesis~(J) holds by heredity as in Stage~5, with $T=\{u,v\}$.
This gives $F_X$ for $g_X$ with $C^1\le4$ and
\[
C^0(F_X,\omega)\le4|X|^2|A|^2+16\frac{n^2|X|^2}{|A|}+4\frac{n^2}{|A|^2}\,\mathbb{E}_A\,C^0(G_{X,A},\omega).
\]

\emph{Stage 2, the two cases.}
The function $h_X$ is the OR, over $x\in X$ and pairs $\{u,v\}\subseteq V\setminus\{x\}$, of ``some witness lies on $\{x,u,v\}$''.
For each of these fewer than $|X|n^2/2$ events, a path of three arcs of weight $1$ loads the three pairs of $\{x,u,v\}$; its end certifies the event, and $C^0=C^1=3$.
\Cref{lem:or} with $k=1$ gives $H_X$ with $C^1\le1$ and $C^0\le9|X|n^2/2$.
\Cref{lem:or} for $h_X\vee g_X$, with $k=1$, gives $G_X$ for $F_P$ with $C^1\le1$ and $C^0(G_X,\omega)\le C^0(H_X,\omega)+4C^0(F_X,\omega)$.

\emph{Stage 1, the sample.}
Every $G_X$ computes $F_P$, so \Cref{lem:or} over all $|X|$-subsets $X$, with $k$ equal to their number, gives $G$ for $F_P$ with $C^1(G)\le1$ and $C^0(G,\omega)\le\mathbb{E}_X\,C^0(G_X,\omega)$.

\emph{Total.}
Substituting the stages into each other, $C^0(G,\omega)$ is at most an absolute constant times
\[
|X|n^2+|X|^2|A|^2+\frac{n^2|X|^2}{|A|}+\frac{n^3|B|^2}{|A|^2}+\frac{n^3}{|B|}+\frac{n^3}{|B|^2}\,\mathbb{E}_{X,A,B,z}|\Delta(X,B,z)|.
\]
Here $X$ is uniform, $A$ is a uniform $|A|$-subset of $V$ independent of $X$, $B$ is a uniform $|B|$-subset of $A$ and $z$ is uniform, so $B$ is a uniform $|B|$-subset of $V$, and $X$, $B$ and $z$ are independent.
All weights depend on loaded values only.
\Cref{lem:contract} removes the empty arcs, and the complexity is $\sqrt{C^0(G)C^1(G)}\le\sqrt{C^0(G)}$.
\end{proof}

\begin{table}[t]
\centering
\renewcommand{\arraystretch}{1.15}
\footnotesize
\begin{tabular}{@{}lllp{4.2cm}@{}}
\toprule
Stage & Rule & Loads & Cost and factor in $C^0$\\
\midrule
1 & OR over $X$ & nothing & average over $X$\\
2 & OR of $H_X$ and $F_X$ & $H_X$: the pairs of $\{x,u,v\}$ & $H_X$ costs $O(|X|n^2)$\\
3 & Johnson over $A\subseteq V$ & $J_X(A)$, $\le|X||A|$ pairs & $|X|^2|A|^2+n^2|X|^2/|A|$, then factor $n^2/|A|^2$\\
4 & OR over apexes $z$ & nothing & factor $n$\\
5 & Johnson over $B\subseteq A$ & $J_z(B)$, $\le|B|$ pairs & $|B|^2+|A|^2/|B|$, then factor $|A|^2/|B|^2$\\
6 & OR over $\Delta(X,B,z)$ & one pair $\{u,v\}$ & $|\Delta(X,B,z)|$\\
\bottomrule
\end{tabular}
\caption{The six stages of the learning graph of \Cref{lem:lg-bound}. Each factor multiplies the cost of all later stages, and all constants are absolute.}
\label{tab:stages}
\end{table}

\begin{proof}[Proof of \Cref{prop:kept-rule}]
For $n<729$ the trivial algorithm reads all $\binom n2$ pairs, a constant number.
For $n\ge729$ take
\[
|X|=\lceil\sqrt{\theta n}\,\rceil,\qquad|A|=\lceil n^{3/4}\theta^{-1/4}\rceil,\qquad|B|=\lceil\sqrt n\,\rceil.
\]
Since $1\le\theta\le n^{1/3}$ we have $|X|\le n$, $|A|\ge n^{2/3}\ge2|B|$ and $2|A|\le2n^{3/4}+2\le n$.
By~(R3), $\mathbb{E}\,|\Delta(X,B,z)|\le\theta|B|^2/|X|$ for every fixed $B$, so the last term of \Cref{lem:lg-bound} is at most $\theta n^3/|X|\le\theta^{1/2}n^{5/2}$.
Each ceiling changes its parameter by a factor at most $2$, and up to such constant factors the other five terms are, in order,
\begin{gather*}
|X|n^2=\theta^{1/2}n^{5/2},\qquad|X|^2|A|^2=\theta n\cdot n^{3/2}\theta^{-1/2}=\theta^{1/2}n^{5/2},\\
\frac{n^2|X|^2}{|A|}=\frac{\theta n^3}{n^{3/4}\theta^{-1/4}}=\theta^{5/4}n^{9/4},\qquad\frac{n^3|B|^2}{|A|^2}=\frac{n^4}{n^{3/2}\theta^{-1/2}}=\theta^{1/2}n^{5/2},\qquad\frac{n^3}{|B|}=n^{5/2}.
\end{gather*}
The third is at most $\theta^{1/2}n^{5/2}$ because $\theta^{3/4}\le n^{1/4}$; this is the only place where $\theta\le n^{1/3}$ is used.
So $F_P$ has an adaptive learning graph of complexity $O(\theta^{1/4}n^{5/4})$, and \Cref{fact:adaptive-lg} gives $\Q(F_P)=O(\theta^{1/4}n^{5/4})$.
No constant depends on $\Sigma$, on $P$, on $\theta$ or on the rule.
\end{proof}

\subsection{Predicates of bounded width}
\label{sec:app-width}

This subsection proves \Cref{thm:width}.
Fix a predicate $P$ of width $w\ge1$ and a cover of the nonempty sets $I(\beta)$ by chains $\mathcal{C}_1,\dots,\mathcal{C}_w$ under inclusion, and let $\Delta_P(X,Y,z)$ be the set of pairs $\{u,v\}\subseteq Y\setminus X$ such that $z\notin\{u,v\}$, $I(\beta_z(u,v))\ne\emptyset$, and no $x\in X$ has $I(\beta_x(u,v))\supseteq I(\beta_z(u,v))$.
Membership depends only on $u$, $v$, $z$, $X$ and the weights between $\{u,v\}$ and $X\cup\{z\}$, so~(R1) holds.
The kept-set idea is Le Gall's~\cite[Section~4]{legall2014triangle}, the learning graph is that of Carette, Lauri\`ere and Magniez~\cite{carette2020extended} as built in \Cref{sec:app-graph}, and the passage to a finite alphabet is that of Belovs and Lee~\cite[Definition~6 and Theorem~9]{belovslee2011}; the new parts are the partial order on the sets $I(\beta)$ and the factor $w$ in \Cref{lem:width-codegree}.

\begin{lemma}[Decomposition for width]
\label{lem:width-decomp}
If no witness has a vertex in $X$, then every witness $(u,v,z)$ has $\{u,v\}\in\Delta_P(X,V,z)$.
Conversely, if $\{u,v\}\in\Delta_P(X,V,z)$ and $\omega(u,v)\in I(\beta_z(u,v))$, then $(u,v,z)$ is a witness.
\end{lemma}

\begin{proof}
Let $(u,v,z)$ be a witness and $e=\omega(u,v)$.
Then $e\in I(\beta_z)$, so $I(\beta_z)\ne\emptyset$, and $u,v,z\notin X$.
For $x\in X$ we have $x\notin\{u,v,z\}$, so $(u,v,x)$ is not a witness and $e\notin I(\beta_x)$; hence $I(\beta_x)\not\supseteq I(\beta_z)$.
For the converse, $z\notin\{u,v\}$ by definition, so $u$, $v$, $z$ are distinct and $P(\omega(u,v);\beta_z)$ holds.
\end{proof}

\begin{lemma}[Codegree for width]
\label{lem:width-codegree}
Let $B\subseteq V$, let $X$ be a uniform $k$-subset of $V$ or consist of $k$ independent uniform draws, and let $z$ be a uniform vertex independent of $X$.
Then $\mathbb{E}\,|\Delta_P(X,B,z)|\le w\binom{|B|}2/(k+1)$ for every weight function.
\end{lemma}

\begin{proof}
Fix a pair $\{u,v\}\subseteq B$.
For an apex $z\notin\{u,v\}$ with $I(\beta_z)\ne\emptyset$, let $c(z)$ be the index of a chain that contains $I(\beta_z)$, and put $L_z=\{y\notin\{u,v\}:I(\beta_y)\in\mathcal{C}_{c(z)}\text{ and }I(\beta_y)\supseteq I(\beta_z)\}$, which contains $z$.
If $z$ keeps $\{u,v\}$, then $X$ misses $L_z$; this has probability at most $(1-|L_z|/n)^k$ in both sampling models.
Let $Z_c$ be the set of apexes $z$ with $c(z)=c$.
Since $\mathcal{C}_c$ is a chain, we can list $Z_c$ as $z_1,z_2,\dots$ with $I(\beta_{z_1})\supseteq I(\beta_{z_2})\supseteq\cdots$, and then $L_{z_j}\supseteq\{z_1,\dots,z_j\}$, so $|L_{z_j}|\ge j$.
Hence
\[
\Pr_{X,z}\bigl[\{u,v\}\in\Delta_P(X,B,z)\bigr]\le\frac1n\sum_{c=1}^w\sum_{j\ge1}\Bigl(1-\frac jn\Bigr)^k\le\frac wn\int_0^n\Bigl(1-\frac yn\Bigr)^kdy=\frac w{k+1},
\]
and summing over the $\binom{|B|}2$ pairs gives the claim.
\end{proof}

For $w=1$ this is the argument of \Cref{lem:codegree}.
The factor $w$ cannot be removed.
Give each vertex a label $\ell\in\{1,\dots,L+1\}$, with $n/k$ vertices for each label up to $L\le k$ and the others labelled $L+1$, and put $\omega(p,q)=\ell(p)+\ell(q)$, $M=4L+1$ and $s=4L+5$.
Every triangle has even weight and $s$ is odd, so there is no triangle of weight $s$; yet for every pair $\{u,v\}$ and every apex $z$ the value $s-s_z(u,v)$ lies in $[M]$, so $I(\beta_z)=\{s-s_z(u,v)\}$, and $z$ keeps the pair exactly when $X$ misses the label class of $z$.
For $z$ with a label up to $L$ this has probability about $1/e$, so a pair outside $X$ is kept with probability about $L/(ek)$, which is $M/(4ek)$ up to lower-order terms, while the width is at most $M$.
Hence \Cref{lem:width-codegree} is tight up to a constant factor for this rule.

\begin{proof}[Proof of \Cref{thm:width}]
\emph{Decision.}
By~(R1), \Cref{lem:width-decomp} and \Cref{lem:width-codegree}, with $\binom{|B|}2/(k+1)\le|B|^2/k$, the sets $\Delta_P$ form a kept-set rule with codegree factor $w$, and \Cref{prop:kept-rule} gives $\Q(F_P)=O(w^{1/4}n^{5/4})$ for $w\le n^{1/3}$.

\emph{Finding.}
We apply \Cref{lem:find} to the set of witness triangles, so we need a decision procedure on every vertex set $U$, of size $N$, at cost $O(w^{1/4}N^{5/4})$.
The width is a property of $P$ and does not depend on $N$.
If $N\ge w^3$, the decision part on $U$ costs $O(w^{1/4}N^{5/4})$, since $w\le N^{1/3}$.
If $N<w^3$, the learning graph of Lee, Magniez and Santha decides $F_P$ on $U$ with $O(N^{9/7})$ queries, since $F_P$ is certified by the three pairs of a triangle~\cite[Section~1 and Lemma~12]{lee2017triangle}, and $N^{9/7}=N^{5/4}N^{1/28}\le w^{3/28}N^{5/4}\le w^{1/4}N^{5/4}$.
So the decision costs at most $Kw^{1/4}N^{5/4}$ on every $U$, for an absolute constant $K$, and \Cref{lem:find} with $\gamma=5/4$ finds a witness with $O(w^{1/4}n^{5/4})$ queries.
\end{proof}

\end{document}